\documentclass{aa}
\usepackage{graphicx}
\usepackage{txfonts}
\usepackage{pdflscape}          
\usepackage{placeins}           
\usepackage{booktabs}
\usepackage{makecell}
\usepackage{url}
\usepackage{xspace}
\usepackage{hyperref}
\hypersetup{
    colorlinks=true,
    citecolor=blue,
    linkcolor=blue,
    filecolor=magenta,
    urlcolor=cyan,
}
\providecommand{\Gaia}{\textit{Gaia}\xspace}

\makeatletter
\newcommand{\citeplong}[1]{{\def\NAT@nmfmt##1{{\NAT@up##1}}\citep{#1}}}
\makeatother

\begin{document}

   \title{Line reverberation mapping of active galactic nuclei with \Gaia\ DR4}
   \subtitle{Photometric and spectroscopic measurements of broad-line regions}
   \titlerunning{Line reverberation mapping of AGN with \Gaia\ DR4}
   \authorrunning{J. W. Seib et al.}
   \author{J. W. Seib\inst{1}\href{https://orcid.org/0009-0007-7791-4002}{\includegraphics[scale=0.5]{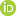}}
   \and
   F. Pozo Nu\~nez\inst{2}\href{https://orcid.org/0000-0002-6716-4179}{\includegraphics[scale=0.5]{orcidicon.png}}}
          
   \institute{Zentrum f\"ur Astronomie der Universit\"at Heidelberg, Landessternwarte, K{\"o}nigstuhl 12, 69117 Heidelberg, Germany
   \\
    \email{juri.seib@stud.uni-heidelberg.de}
    \and
    Astroinformatics, Heidelberg Institute for Theoretical Studies, Schloss-Wolfsbrunnenweg 35, 69118 Heidelberg, Germany}
   \date{Received ??, 2026; accepted ??, 2026}

  \abstract
{Reverberation mapping (RM) provides a direct measurement of the size of the broad-line region (BLR) in active galactic nuclei (AGN) and forms the basis of virial black hole mass estimates.
However, the observational demands of dedicated monitoring campaigns have limited the number of AGN with measured BLR sizes. \Gaia\ Data Release~4 (DR4) provides multi-epoch low-resolution BP/RP spectroscopy over a baseline of 66 months, opening new opportunities for BLR RM.}
{We investigate the feasibility of measuring BLR sizes using \Gaia\ epoch spectroscopy and establish the observational conditions under which reliable emission-line delays can be recovered.}
{Starting from a compilation of 1187 AGN targeted by previous RM campaigns, we selected 412 sources for analysis of their Gaia epoch spectroscopy and photometry. We extracted continuum and emission-line light curves using a forward-modelling approach that accounts for the instrumental response of Gaia. Time delays were measured using the interpolated cross-correlation function.
The reliability of the measurements was assessed using simulations, control stars, and individual robustness tests.}
{We report seven H$\alpha$ and four H$\beta$ time-delay measurements in nine AGN at $z<0.4$ and $G<17.5$\,mag. Reliable lag recovery is favoured by emission-line light curves with signal-to-noise ratios $\gtrsim10$. No reliable delays were recovered for the ultraviolet emission lines, primarily owing to their low signal-to-noise ratios and the difficulty of separating line and continuum variability.}
    {Our results demonstrate that \Gaia\ epoch spectroscopy enables BLR RM in bright, low-redshift AGN despite its limited spectral resolution and sparse temporal sampling. The recovery of Balmer-line delays establishes Gaia as a complementary resource for BLR RM studies. The observational constrains identified in this work provide a basis for selecting suitable candidates for future investigations of BLR sizes using Gaia epoch spectroscopy.}


   \maketitle
   \nolinenumbers

\section{Introduction}\label{sec:introduction}

The broad-line region (BLR) of active galactic nuclei (AGN) provides a unique probe of the gas dynamics in the vicinity of accreting supermassive black holes (SMBHs).
Although the spatial extent of the BLR remains unresolved in the vast majority of AGN, its characteristic size can be determined through the delayed response of broad emission lines to variations in the ionising continuum. This technique, known as reverberation mapping (RM) \citep{Blandford1982}, relates the rest-frame time delay $\tau_{\rm rest}$ to a characteristic BLR radius $R_{\rm BLR}=c\tau_{\rm rest}$, with $c$ the speed of light.
When combined with measurements of the broad emission-line widths, RM provides one of the most widely used methods for estimating SMBH masses in AGN \citep{Shen2013}.

Assuming that the dynamics of the BLR gas are predominantly governed by the gravitational potential of the central SMBH, the black hole mass can be estimated as

\begin{equation}\label{Mbh}
    M_{\rm BH} = f\frac{R_{\rm BLR}\Delta V^2}{G},
\end{equation}
where $\Delta V$ is a measure of the velocity width of the broad emission line, $G$ is the gravitational constant, and $f$ is the dimensionless virial factor accounting for the geometry, inclination, and kinematics of the BLR.
RM campaigns have established an empirical relation between the BLR radius and the continuum luminosity of AGN, particularly for the H$\beta$ emission line \citep{Kaspi2000,Bentz2013}.
This radius--luminosity ($R$-$L$) relation forms the basis of single-epoch virial black hole mass estimators \citep{Shen2013}.
Extending the sample of AGN with measured BLR sizes across a broad range of luminosities and redshifts is therefore essential for improving the calibration of these mass estimators.

\begin{figure*}
   \centering
    \includegraphics[width=1\linewidth]{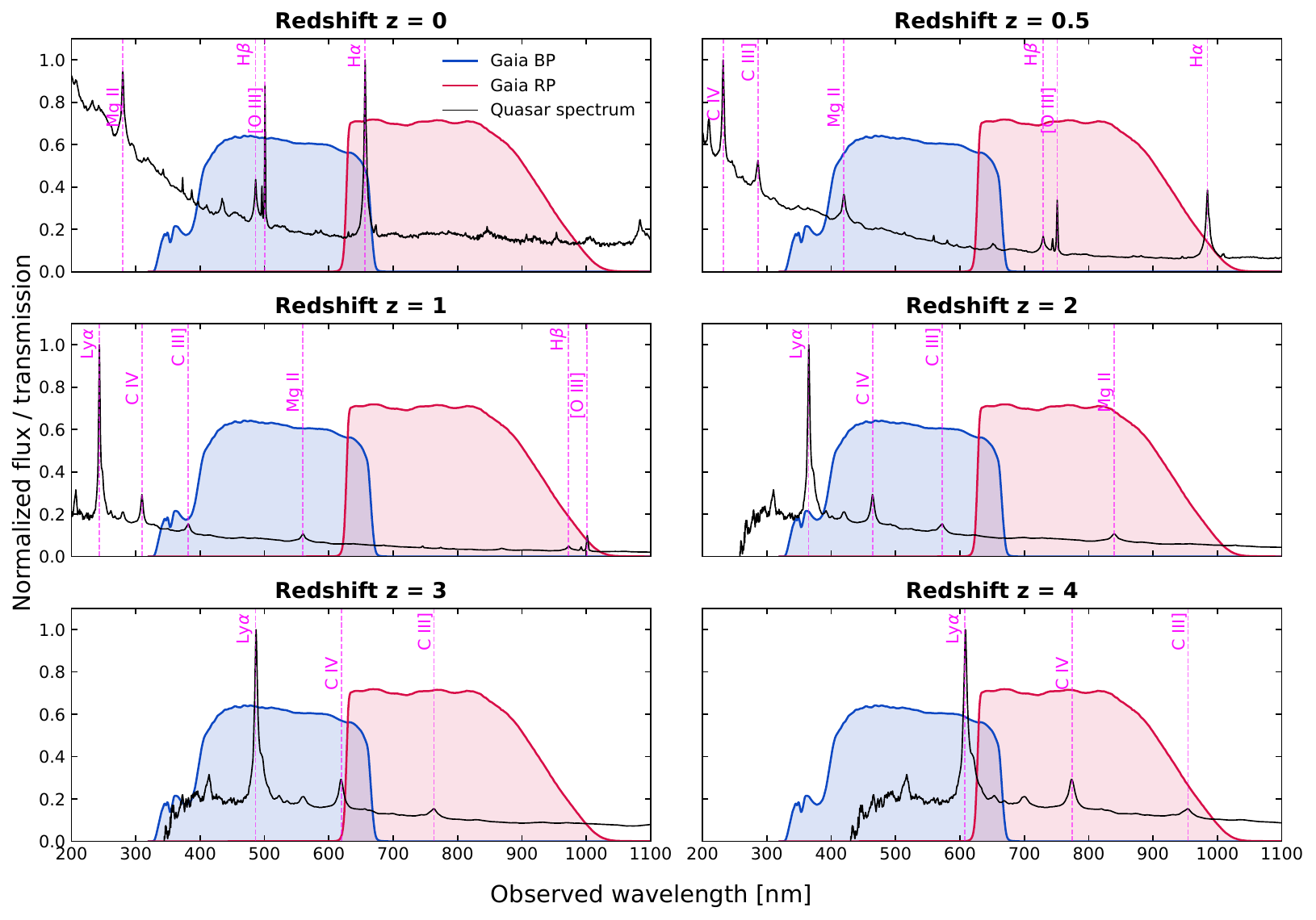}
    \caption{Wavelength coverage of the \Gaia BP and RP photometers relative to a composite of quasar spectrum at different redshifts. The black solid lines show the composite spectrum
            constructed from optical SDSS spectra \citep{Vandenberk2001} and near-infrared IRTF spectra \citep{Glikman2006}. The blue and red curves are the
           respective Gaia BP and RP transmission curves \citep{GaiaCollaboration2026}.
            The magenta dashed lines indicate the wavelengths of prominent emission lines.}
    \label{fig:gaia_qso_coverage}
\end{figure*}

Over the past three decades, dedicated RM campaigns have measured BLR sizes in both nearby Seyfert galaxies and luminous quasars at high redshifts \citep{Grier2012,Lira2018,Hu2021,Kaspi2021,Shen2024,Hu2025,Bai2026,McDougall2026}. 
Complementary to spectroscopic RM, photometric RM has been demonstrated to provide reliable BLR size measuremnts using combinations of photometric filters that trace the continuum and broad emission-line variability \citep{Haas2011,Pozo2012,Chelouche2012}.
Despite these advances, the number of AGN with measured BLR sizes remains relatively small.
The compilation of \citet{Seib2026}, for example, contains 1187 AGN targeted by previous RM campaigns, of which 465 have published emission-line delays.

The fourth data release of the \Gaia mission \citep{GaiaCollaboration2026} provides, for the first time, multi-epoch low resolution spectroscopy together with photometric measurements over a baseline of 66 months.
In our companion study \citep{Pozo2026}, we investigated the use of Gaia epoch spectroscopy for measuring continuum RM delays.
Extending this approach to BLR RM requires the reconstruction of individual emission-line light curves from the low-resolution Gaia spectra, for which the contrast of the emission lines relative to the underlying continuum and the presence of blended spectral features are particularly important.

In this work, we investigate the feasibility of BLR RM using \Gaia DR4 epoch spectroscopy for a sample of AGN that were previously targeted by RM campaigns.
We develop a forward-modelling approach to reconstruct continuum and emission-line light curves, investigate the reliability of the recovered delays, and establish the observational conditions under which BLR sizes can be measured with Gaia.

This paper is organised as follows.
In Sect.~\ref{sec:data}, we describe the \Gaia data and the sample selection.
In Sect.~\ref{sec:lightcurves}, we present the methodology for extracting continuum and emission-line light curves. 
The time-delay analysis and the results are presented in Sections~\ref{sec:delays}  and~\ref{sec:results}, respectively. 
In Sect.~\ref{sec:discussion}, we discuss our results in the context of previous RM studies and the limitations of \Gaia for BLR RM. 
Our conclusions are summarised in Sect.~\ref{sec:conclusions}.
Throughout this work, we adopt a flat $\Lambda$CDM cosmology with $H_0=70$\,km\,s$^{-1}$\,Mpc$^{-1}$ and $\Omega_{\rm m}=0.3$.

\section{Data and sample}\label{sec:data}

\subsection{\Gaia\ DR4 data products}\label{sec:products}

\Gaia DR4 provides epoch photometry and low-resolution spectroscopy over the first 66 months of the mission \citep{GaiaCollaboration2026}.
The observations include photometric measurements in the $G$, $G_{\rm BP}$, and $G_{\rm RP}$ bands,  as well as individual spectra obtained with the BP and RP photometers, covering wavelength ranges of 330-680\,nm and 640-1050\,nm, respectively, at a spectral resolution 
of $R\sim30$-$70$.

Figure~\ref{fig:gaia_qso_coverage} illustrates the wavelength coverage of the BP and RP photometers relative to a composite quasar spectrum at different redshifts. 
Depending on the redshift of the source, the Gaia spectra provide access to several prominent broad emission lines, including H$\alpha$, H$\beta$, \ion{Mg}{II}, \ion{C}{III}], \ion{C}{IV}, and Ly$\alpha$.

For each AGN in our sample, we retrieved the epoch photometry, epoch BP/RP spectra, and mean BP/RP spectrum from the Gaia archive \citep{deBruijne2026}. 
We construct continuum and emission-line light curves by fitting the individual epoch  spectra. 
The extraction of the broad emission-line fluxes takes into account contributions from blended spectral features, such as [\ion{O}{III}] in the H$\beta$ complex, and makes use of independent spectral templates from the literature when available.
The details of the spectral decomposition are described in Sect. \ref{sec:lightcurves}.
The $G$-band photometry is used as an alternative continuum driver for the time-delay analysis.

The temporal sampling of individual sources is determined by the \Gaia scanning law.
Individual transits typically occur in groups separated by intervals of several weeks. 
We combine transits separated by less than 0.5\,d into a single epoch, hereafter referred to as a \textit{visit}.
Assuming that the intrinsic AGN variability within a visit is negligible compared to the measurement uncertainties, the scatter between individual transits can be used to assess the precision of the measurements.

\subsection{Sample selection}\label{sec:sample}

Our initial sample is drawn from the compilation of 1187 AGN targeted by previous
RM campaigns presented by \citep{Seib2026}, of which 465 have published emission-line delays.
Measurements of black hole masses, continuum luminosities, and broad emission-line widths are available for the majority of these sources.

We cross-matched the compilation with the \Gaia DR4 catalogue using a search radius of 2\,arcsec, yielding Gaia counterparts for 696 AGN.
To minimise the risk of misidentification, we retained only sources with a single Gaia counterpart within the search radius, reducing the sample to 685 AGN. 
We further required a minimum of 50 individual Gaia transits per source to exclude
the most sparsely sampled objects, leaving 454 AGN.

Based on the wavelength coverage of the Gaia spectra and the redshift of each source, we constructed four subsamples comprising 122 AGN for H$\alpha$, 203 for H$\beta$, 363 for \ion{Mg}{II}, and 256 for \ion{C}{IV}. 
These subsamples are not mutually exclusive, since multiple broad emission lines may be accessible within the Gaia spectral range for a given AGN.

To select sources with time delays that could potentially be recovered given the temporal sampling and baseline of Gaia, we retained AGN with previously measured or expected observed-frame delays between 60\,d and 66 months.
When no published delays was available, we estimated the expected delay from the continuum luminosity using the $R$-$L$ relation of \cite{Shen2024} for \ion{C}{iv}, \ion{Mg}{ii} and H$\alpha$, and that of \cite{Seib2026} for H$\beta$. 
Sources for which neither a published delay nor a luminosity measurement was available were also retained.

Following these selection criteria, the H$\alpha$, H$\beta$, \ion{Mg}{ii}, and \ion{C}{iv} subsamples comprised 61, 122, 356, and 247 AGN, respectively, of which 12, 33, 13 and 5 have previously published lags.
The final sample consists of 412 individual AGN.
For each source, we extracted light curves for all accessible emission-line complexes, regardless of the subsample through which the source was selected.

The sample was designed to investigate the feasibility of BLR RM with \Gaia DR4 using a population of previously studied AGN, rather than to provide a representative selection of the overall AGN population.

\section{Light curve extraction}\label{sec:lightcurves} 
\subsection{Forward modelling and spectral decomposition}\label{sec:forward}\label{sec:epochspectra}\label{sec:published}

To extract continuum and emission-line light curves from the Gaia epoch spectra, we adopt the forward-modelling approach described and validated for continuum RM by \citep{Pozo2026} (their Sect. 3 and Appendix B).
The Gaia DR4 epoch spectra consist of 60 samples on a pseudo-wavelength grid, with fluxes and corresponding uncertainties expressed in units of electrons per second. 
Since the epoch spectra are partially calibrated and retain a dependence on the instrumental 
configuration of each transit, the spectral model of each source is projected onto the instrumental configuration of the individual observations.

Following \citep{Pozo2026}, we decompose the published DR4 mean spectrum of each source into continuum and emission-line components, allowing their amplitudes to vary independently at each transit.
The predicted samples for transit $j$ are given by

\begin{equation}\label{eq:spec_pred}
\mathbf{m}_j = \mathbf{A}_j \mathbf{D}_j
\left[
g_j \mathbf{b}_{\rm C} + h_j \mathbf{b}_{\rm S}
+ \sum_L \ell_{L,j} \mathbf{e}_L
\right] + \beta_j \mathbf{1},
\end{equation}
where $\mathbf{D}_j$ is the design matrix evaluating the spectral
basis functions on the sampling grid of transit $j$, and $\mathbf{A}_j$ is the
corresponding instrumental response matrix, accounting for the response function, line-spread function, and flux losses \citep{Carrasco2021}.
Both matrices were evaluated using \texttt{GaiaXPy} 3.0.0 \citep{GaiaXPy} and the
instrument model released with DR4.

The vectors $\mathbf{b}_{\rm C}$ and $\mathbf{e}_L$ represent the spectral coefficients of the continuum and the emission-line complexes, respectively, and $\mathbf{b}_{\rm S}$ represents 
the continuum multiplied by $\ln(\lambda/\lambda_{\rm p})$, where $\lambda_{\rm p}$ is a pivot wavelength. 
The parameters $g_j$, $h_j$, and $\ell_{L,j}$ describe the continuum amplitude, changes in the continuum slope, and the relative fluxes of the emission-line complexes, respectively, while 
$\beta_j$ represents a residual background. 
These parameters are determined simultaneously through weighted least-squares fitting of the individual epoch spectra.

In contrast to our previous investigation, which focused on the variability of the continuum components, here we investigate the temporal variations of the individual emission-line complexes. 
At the spectral resolution of Gaia, these complexes may include contributions from several unresolved emission features. 
The definition and extraction of the emission-line complexes are described in the following subsection.

\subsection{Emission-line light curves}\label{sec:lines}

\subsubsection{Emission-Line complexes}\label{sec:complexes}

At the spectral resolution of Gaia, individual broad emission lines cannot always be separated from neighbouring narrow emission lines and other blended spectral features. 
We therefore define emission-line complexes consisting of the broad emission line of interest and its unresolved contributions. 
Table~\ref{tab:complexes} summarises the rest-frame wavelength intervals and components of the 
emission-line complexes considered in this work.
For each source, we include a complex in the spectral model if its excess above the local continuum exceeds 0.1 samples of continuum and its observed wavelength lies within the adopted wavelength range of 390-1000\,nm.

\begin{table*}
\centering
\caption{Emission-line complexes considered in the spectral 
decomposition. All rest-frame wavelengths are given in vacuum 
in units of \AA. The \emph{components} column lists the emission 
lines included in each complex, while the \emph{blends} column 
indicates additional unresolved spectral features that may 
contribute to the measured flux. The \emph{iron blend} column 
identifies the underlying Fe\,II pseudo-continuum. For the 
fitting of the epoch spectra, the template windows are defined 
in units of pseudo-wavelength samples around the position 
of each complex.}

\label{tab:complexes}
\resizebox{\textwidth}{!}{
\begin{tabular}{l c l l l l}
\hline\hline
Complex & Window & Components (counted) & Blends (not separated) & Iron blend \\
\hline
Ly$\alpha$ & 1195--1290 & Ly$\alpha$ 1215.67, \ion{N}{v} 1240.81 & \ion{Si}{ii} 1263; blue wing absorbed by the Ly$\alpha$ forest & -- \\
\ion{C}{iv} & 1470--1620 & \ion{C}{iv} 1549.48 & \ion{He}{ii} 1640 + \ion{O}{iii}] 1663 (red shelf), \ion{Si}{ii} 1527 & -- \\
\ion{C}{iii}] & 1830--1970 & \ion{C}{iii}] 1908.73, \ion{Al}{iii} 1857.40 & \ion{Si}{iii}] 1892, \ion{Fe}{iii} & -- \\
\ion{Mg}{ii} & 2700--2900 & \ion{Mg}{ii} 2799.12 & Balmer continuum & UV (Fe\,II) \\
H$\beta$ & 4760--5060 & H$\beta$ 4862.68, [\ion{O}{iii}] 5008.24 + 4960.30 (1:2.98) & \ion{He}{ii} 4686, host stellar features & optical (Fe\,II) \\
H$\alpha$ & 6400--6750 & H$\alpha$ 6564.61 & [\ion{N}{ii}] 6550, 6585, [\ion{S}{ii}] 6718, 6733, host & -- \\
\hline
\end{tabular}}
\end{table*}

The emission-line components within each complex are represented by a common amplitude in the spectral model. 
This does not imply that all components exhibit the same intrinsic variability. 
In particular, contributions from narrow emission lines, such as [\ion{O}{iii}] in the 
H$\beta$ complex, and [\ion{N}{ii}] in the H$\alpha$ complex, are expected to remain approximately constant over the observational baseline of Gaia and therefore dilute the fractional variability of the corresponding complexes.
The underlying iron blends are included in the pseudo-continuum (Sect.~\ref{sec:templates}), while host-galaxy emission, the Balmer continuum, and absorption features are not modelled explicitly.

\subsubsection{Extraction of emission-line fluxes}\label{sec:fit_lines}

The relative fluxes of the emission-line complexes are determined simultaneously with the continuum parameters using Eq.~\ref{eq:spec_pred}. 
The fit minimises the weighted squared residuals between the observed and modelled epoch spectra, using the published uncertainties of the individual spectral samples, rescaled by an empirical factor for each photometer (Sect.~\ref{sec:lc_errors}), and accounting for the instrumental response $\mathbf{A}_j$ of each transit. 
A weak prior constraints the residual background to remain close to a small constant, while spectral samples flagged as unreliable by the Gaia processing pipeline are excluded from the fit (Sect.~\ref{sec:masking}).

Unlike conventional parametric fits of emission-line profiles in higher-resolution spectra, the shape of each emission-line 
complex is represented by a template $\mathbf{e}_L$, defined by the excess of the DR4 mean spectrum above the underlying 
continuum (Sect.~\ref{sec:templates}). 
The amplitude $\ell_{L,j}$ is an unconstrained linear parameter and is therefore not restricted to positive values. 
For faint sources or weak emission lines, measurement noise may result in negative amplitudes. 
We retain these measurements in the extracted light curves to avoid introducing a systematic bias in the flux measurements.

\subsubsection{Adopted and anchored templates}\label{sec:templates}

The emission line template $\mathbf{e}_L$ represents the fraction of the DR4 mean spectrum $M$, expressed in counts on the
pseudo-wavelength grid, attributed to the emission-line complex within its window $W_L$.
The remaining spectral contributions, including the underlying continuum, are represented by
$\mathbf{b}_{\rm C}$ and $\mathbf{b}_{\rm S}$. 
The definition of the continuum beneath an emission-line complex therefore determines the flux assigned to the template
and affects the sensitivity of the recovered emission-line amplitude to continuum variations.
We consider two approaches for constructing these templates.

\paragraph{Adopted model.}
The adopted model is the model applied to the entire sample and requires no additional spectroscopic information beyond the Gaia DR4 mean spectrum of the source. 
The local continuum beneath each emission-line complex is estimated by linear interpolation between two continuum windows located on either side of $W_L$. 
The  emission-line template is defined as the excess of the mean spectrum above this interpolated continuum,
\begin{equation}\label{eq:adopted}
    e^{\rm ad}_L(u)=\bigl[M(u)-c^{\rm ad}_L(u)\bigr]\,\Theta_L(u),
\end{equation}
where $u$ is the pseudo-wavelength, $c^{\rm ad}_L(u)$ is the interpolated continuum, and
$\Theta_L(u)$ is unity within the window $W_L$ and zero elsewhere.
The half-width of the window is defined in units of spectral samples.
The resulting template is expressed in the same basis of spline functions as the published DR4 mean spectrum, allowing it to be incorporated into the forward model of Eq.~\ref{eq:spec_pred}.

The approximation of the local continuum by a straight line in the count spectrum may become unreliable in wavelength regions where the instrumental response changes rapidly, such as for the H$\beta$ complex of low-redshift sources in the BP spectra.
Consequently, a fraction of the continuum flux may be attributed to the emission-line template, or vice versa. 
In particular, contributions from continuum variability to the reconstructed emission-line light curves may bias the recovered delays towards zero. 
We investigate the effects of continuum leakage in Appendix~\ref{app:leakage}.

\paragraph{Anchored model.}

The anchored model uses independent spectroscopic information to constrain the contribution of the emission-line complex relative to the underlying continuum.
We construct anchored templates for the H$\alpha$, H$\beta$, \ion{Mg}{ii} and \ion{C}{iv} complexes.
For each source and emission-line complex, we determine the rest-frame line-to-continuum ratio $\rho_L(\lambda)$ using the following sources, in order of preference.

\begin{enumerate}
    \item \emph{SDSS spectroscopy.} 
    We use SDSS DR17 spectra matched within a radius of $3''$) when the available wavelength coverage includes all 
relevant fitting windows. The local continuum is modelled by a straight line, including an additional broadened Fe\,II component in the case of H$\beta$ (optical) and \ion{Mg}{ii} (UV).
    The width of the Fe\,II component is explored over a grid of 1000-6000\,km\,s$^{-1}$. 
    We adopt the model with the lowest reduced $\chi^2$ 
    among those yielding a positive Fe\,II amplitude and 
    a positive excess within the emission-line window. 
    If these conditions are not satisfied, we retain only 
    the linear continuum component. The line-to-continuum 
    ratio is then defined as $\rho_L=(f-n)/n$, where $f$ 
    is the observed spectrum and $n$ is the fitted 
    continuum, including the Fe\,II contribution when 
    applicable. The resulting profile is tapered over 
    $15$\,\AA\ at the edges of the emission-line window.
    
    \item \emph{Published spectroscopic measurements.}
    For sources without a suitable SDSS spectrum, or for 
    which the spectral fitting or template construction 
    is unsuccessful, we use emission-line measurements 
    from the catalogues of \cite{Wu&Shen,Marziani2003,BG}. 
    The broad emission line is represented by a Gaussian 
    profile constructed from its published rest-frame 
    equivalent width and FWHM. For the H$\beta$ complex, 
    we include the [\ion{O}{iii}] doublet using the 
    published equivalent width and width of the 5007 line 
    (4959 scaled by 1/2.98 \citep{Storey&Zeippen2000}).

    For complexes containing an underlying Fe\,II blend, 
    we use the published Fe\,II equivalent width and 
    width to divide the emission-line profile by 
    $1+S\,F(\lambda)$, where $F$ represents the broadened 
    Fe\,II template and $S$ its strength. This correction 
    accounts for the fact that the published emission-line 
    equivalent widths are measured relative to the 
    power-law continuum, whereas the local continuum 
    beneath the emission-line complex in our model 
    includes the Fe\,II contribution.
\end{enumerate}
The Fe\,II templates are taken from the PyQSOFit distribution
\citep{Guo2018}, comprising the optical template of blend of \cite{BG} and the UV template compiled from
\citet{Vestergaard2001,Salviander2007} and \cite{Tsuzuki2006}. 
The strength and width of the Fe\,II components are determined 
individually for each source. For sources without suitable 
SDSS spectra or published spectroscopic measurements, only 
the adopted model is used.

The rest-frame profile is shifted to the observed frame, mapped onto the pseudo-wavelength grid, and convolved with a Gaussian approximating the local line-spread function $\rho_L(u)$.
The width of that Gaussian is determined for each source by fitting the DR4 mean spectrum in the vecinity of the emission-line complex. 
The anchored emission-line template and the underlying continuum are then defined as
\begin{equation}\label{eq:anchored}
  e^{\rm anc}_L(u)=M(u)\,\frac{\rho_L(u)}{1+\rho_L(u)},\qquad
  c^{\rm anc}_L(u)=\frac{M(u)}{1+\rho_L(u)} ,
\end{equation}
such that $M=c^{\rm anc}_L+e^{\rm anc}_L$ by construction. As in the adopted model, the Fe\,II contribution remains in 
$c^{\rm anc}_L$ as part of the underlying pseudo-continuum. 
The main difference is that the anchored model constrains the relative contributions of the emission line and the continuum using independent spectroscopic information.

The anchored templates are expressed in the same basis of 
spline functions as the published DR4 mean spectrum and 
propagated through the instrumental response 
$\mathbf{A}_j\mathbf{D}_j$. The fitting procedure described 
in Eq.~\ref{eq:spec_pred} is repeated for each transit with 
$\mathbf{e}^{\rm anc}_L$ in place of $\mathbf{e}^{\rm ad}_L$. 
The emission-line light curves $\ell^{\rm anc}_{L,j}$ 
obtained in this way are referred to as the anchored 
light curves.
Since the external spectroscopic measurements are not 
contemporaneous with the \Gaia epochs, the equivalent 
widths used to construct the anchored templates may differ 
from those during the \Gaia observing period. Nevertheless, 
the templates are constructed independently of the 
time-delay analysis and are not adjusted to obtain a 
particular delay.

\subsection{Continuum light curves}

Following \citet{Pozo2026}, the fitted continuum amplitudes 
$g_j$ in Eq.~\ref{eq:spec_pred} provide the BP and RP 
continuum light curves relative to the DR4 mean spectrum 
of each source. Although the strongest emission-line 
complexes are separated from the continuum, the extracted 
light curves may still contain contributions from the 
host galaxy, blended Fe\,II emission, unresolved emission 
lines, and diffuse continuum emission from the BLR.

Throughout this work, we use the continuum extracted from 
the BP spectra as the primary driving light curve, hereafter 
referred to as the spectroscopically extracted continuum. 
As an alternative continuum driver, we use the published 
$G$-band photometry, which generally provides a higher S/N. 
However, unlike the spectroscopically extracted continuum, 
the $G$-band light curve also contains contributions from 
the strongest emission-line complexes. We therefore 
compare the delays obtained with both continuum drivers 
to assess the sensitivity of our measurements to the 
choice of driving light curve.

\begin{figure*}
   \centering
   \includegraphics[width=1\linewidth]{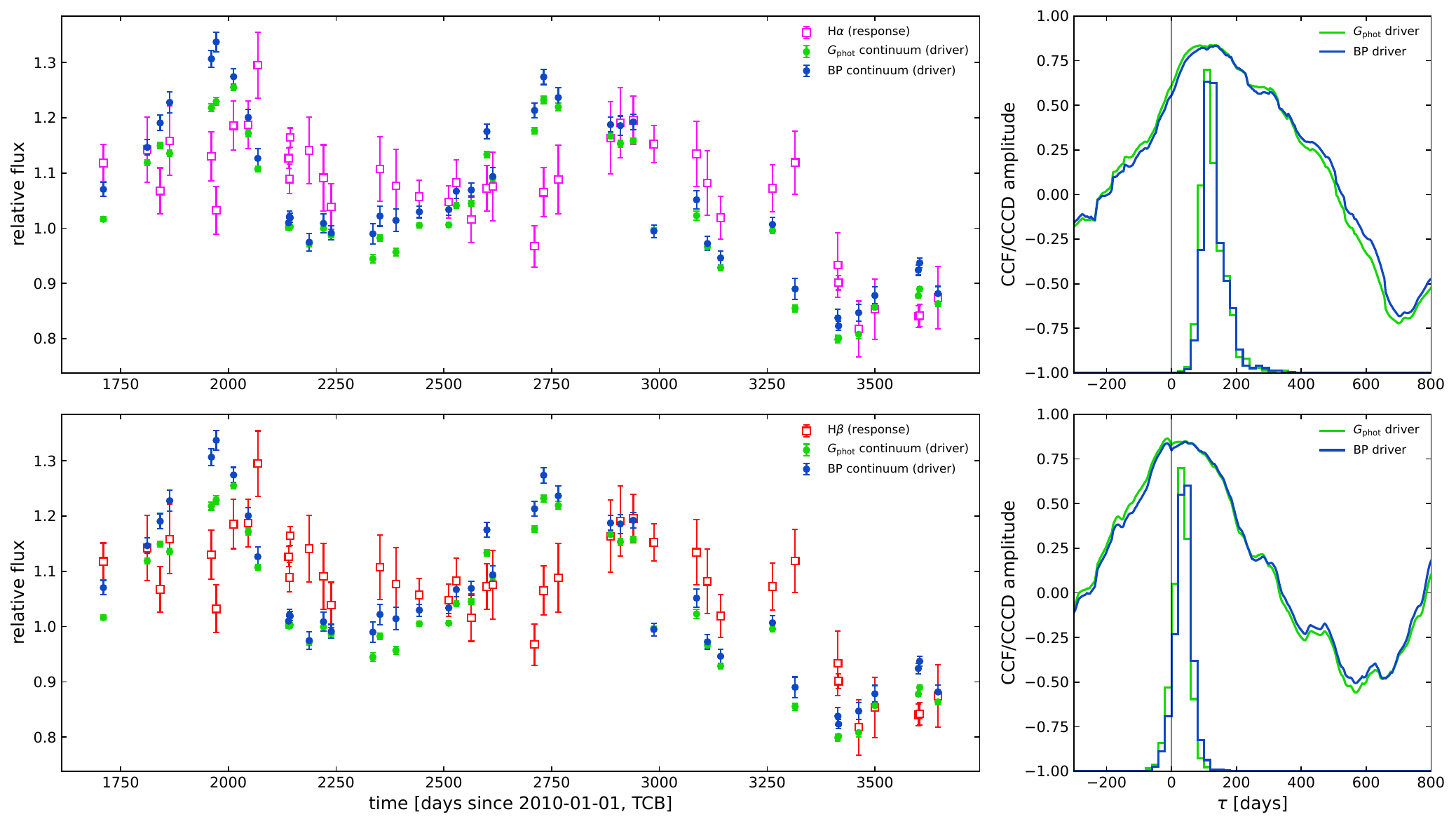}
   \caption{\Gaia DR4 emission-line RM results of PG 1402+261.
            Left: Continuum and emission-line light curves. Blue and green markers
            represent the spectroscopically extracted $BP_{\rm spec}$ continuum and the $G_{\rm phot}$
            measurements, respectively. The H$\alpha$ (upper panel, magenta) and H$\beta$ (lower panel, red) light curves are obtained using the adopted spectral model.
            Right: ICCFs and corresponding CCCDs for the H$\alpha$ and H$\beta$ light curves, obtained using 
            the $BP_{\rm spec}$ (blue) and $G_{\rm phot}$ (green) continuum drivers.}
    \label{fig:PG_1402+261}
\end{figure*}

\subsection{Selection of transits and masking of data}\label{sec:masking}

To ensure the reliability of the extracted light curves while 
preserving the temporal coverage of the Gaia observations, 
we apply the following data selection criteria.

\paragraph{Samples within a transit.}
Spectral samples flagged as unreliable by Gaia are excluded 
from the fit. We retain only transits with at least $30$ 
valid samples.

\paragraph{Processing flags.}
Transits flagged as unusable owing to missing data, truncated 
windows, failed predicted positions, or missing or failed 
calibration are excluded. Transits with informational flags 
are retained.

\paragraph{Outliers.}
We exclude transits with anomalous flux measurements, which 
may arise from unrelated sources entering the observational 
window, and transits with a $\chi^2$ exceeding five times 
the corresponding median value for the source 
\citep[Appendix B.2]{Pozo2026}.

\paragraph{Photometry.}
For the published epoch photometry ($G$, $G_{\rm BP}$, 
$G_{\rm RP}$), we retain only transits contributing to the 
Gaia mean photometry and apply the DR4 uncertainty 
renormalisation. BP and RP photometric measurements are 
excluded when more than $5\,\%$ of the counts originate 
from masked samples or samples outside the valid range 
of our instrumental model \citep[Appendix B.5]{Pozo2026}.

\subsection{Uncertainties of the light curves}\label{sec:lc_errors}
The uncertainties of the extracted light curves account for 
measurement noise, the repeatability of individual transits, 
and additional instrumental calibration uncertainties.

\paragraph{Formal errors.}
The formal uncertainties of the fitted amplitudes account 
for the photon and background noise and the degeneracy 
between the fitted continuum and emission-line components. 
For faint sources and weak emission-line complexes, these 
uncertainties may exceed the fitted amplitudes.

\paragraph{Empirical scaling and visit averaging.}
The published spectral sample uncertainties are empirically 
rescaled for each photometer. The formal uncertainties of 
the fitted amplitudes are further increased, when necessary, 
to account for the scatter among transits within individual 
visits. The measurements within each visit are combined 
using inverse-variance weights.

\paragraph{Calibration floor.}
Additional calibration uncertainties are estimated using 
two apparently non-variable single stars selected within 
$0.5^\circ$ of each AGN and within $0.6$\,mag of its 
$G$ magnitude. The control stars are observed during the 
same Gaia scans and processed in the same way as the AGN. 
The mean excess scatter between visits of the two control 
stars is added in quadrature to the visit uncertainties 
\citep[Appendix B.4]{Pozo2026}.

\paragraph{Continuum and photometry.}
The uncertainties of the spectroscopically extracted continuum 
are determined in the same way as those of the emission-line 
light curves. For the published epoch photometry, the DR4 
uncertainty renormalisation replaces the empirical scaling, 
and the calibration uncertainty is added in quadrature.

\section{Delay measurement}\label{sec:delays}

\subsection{Light curve variability}\label{sec:lc_var}

To quantify the intrinsic variability of the continuum and emission-line light curves, we calculate the fractional
variability amplitude $F_{\rm var}$ \citep{Rodrigues1997} as

\begin{equation}\label{eq:fvar}
    F_{\rm var} = \frac{\sqrt{\sigma^2-\langle\sigma^2_{\rm err}\rangle}}{\langle F\rangle},
\end{equation}
where $\sigma^2$ is the flux variance, $\langle\sigma^2_{\rm err}\rangle$ is the mean squared measurement uncertainty, and $\langle F\rangle=1$ is the mean flux of the normalised light curve. The uncertainty of 
$F_{\rm var}$ is estimated as
\begin{equation}
    \Delta F_{\rm var} = \frac{1}{F_{\rm var}}\sqrt{\frac{1}{2N}}\frac{\sigma^2}{\langle F\rangle^2},
\end{equation}
where $N$ is the number of visits.

We classify an emission-line light curve as exhibiting 
\emph{line variability} when the probability of obtaining 
the observed scatter under the hypothesis of constant flux 
is $p_{\rm const}<10\%$. We define \emph{strong line variability} 
when $p_{\rm const}<1\%$, $F_{\rm var}/\Delta F_{\rm var}\geq3$, 
the excess rms is at least twice the median measurement 
uncertainty, and the light curve contains at least 25 visits. 
Light curves that do not satisfy either definition are 
classified as \emph{line variability not detected}, but 
are retained in the time-delay analysis for completeness 
and visual inspection.

\subsection{Cross-correlation and uncertainties}\label{sec:iccf}\label{sec:frrss}

We measure the time delay between the continuum and emission-line
light curves using the interpolated cross-correlation function (ICCF;
\citealt{Gaskell1986,White1994}). The ICCF is calculated 
as the mean of the correlation coefficients obtained by linearly 
interpolating each light curve at the shifted times of the 
other, without extrapolation. We evaluate the ICCF over a lag 
range of $-300$ to $+800$\,d in steps of 4\,d.
The upper limit of $800$\,d was adopted to retain 
sufficient temporal overlap between the light curves, 
given that the observing baselines of individual sources 
range from approximately $1370$ to $2000$\,d.

The ICCF centroid is calculated as
\begin{equation}\label{eq:cent}
    \tau_{\rm cent}=\frac{\sum_nr\left(\tau_n\right)\tau_n}{\sum_nr\left(\tau_n\right)}
\end{equation}
where the summation extends over the contiguous interval around the maximum
correlation coefficient $r_{\rm max}$ for which
$r(\tau) \geq 0.8\,r_{\rm max}$. 
A centroid is accepted if $r_{\rm max} \geq 0.2$ and the centroid interval does not reach
either boundary of the lag-search range.

We estimate the uncertainties using 2000 realisations of flux randomisation and random subset 
selection (FR/RSS; \citealt{Peterson1998,Peterson2004}). 
The adopted delay is the median of the resulting cross-correlation centroid
distribution (CCCD), with uncertainties given by its central 68\%
interval. Further details on the ICCF and FR/RSS procedure are described in 
\citet{Pozo2026}.

Figure~\ref{fig:PG_1402+261} illustrate the time-delay measurements for PG 1402+261 ($z=0.16$,
$G=15.8$, $43$ visits), for which we recover the best-resolved H$\alpha$ and H$\beta$ line responses in our sample. 
All delays are given in the observed frame, unless otherwise stated, with positive delays indicating that the emission-line light curve lags the continuum driver.

\begin{table}
    \centering
    \caption{Number of emission-line light curves in each 
variability category for the six emission-line complexes, 
according to the criteria defined in Sect.~\ref{sec:lc_var}.}
    \label{tab:samp_var}
    \begin{tabular}{l l l l}
    \hline\hline
    Line &  \makecell[l]{Strong line\\variability} & Line variability & no line variability\\
    \hline
    H$\alpha$ & 8 & 39 & 31\\
    H$\beta$ & 10 & 24 & 82\\
    \ion{Mg}{ii} & 0 & 1 & 252\\
    \ion{C}{iii]} & 0 & 2 & 216\\
    \ion{C}{iv} & 0& 0 & 144\\
    Ly$\alpha$ & 0 & 0 & 86 \\
    \hline
    \end{tabular}
\end{table}

\subsection{Significant detections}\label{sec:validity}\label{sec:zerotest}

To assess the statistical significance of the measured 
correlations and delays, we simulate light curves using 
a damped random walk (DRW, \citealt{Kelly2009}), adopting 
the temporal sampling and measurement uncertainties of 
the observed light curves and a damping timescale estimated 
from the $G$-band light curve \citep{Pozo2026}. The simulated 
light curves are analysed using the same procedure as the 
observations.

We consider two statistical measures. The first, 
$p_{\rm rmax}$, quantifies the probability that independent 
DRW realisations produce a maximum correlation coefficient 
at least as high as the observed value. The second, $p_0$, 
tests the zero-delay hypothesis by assuming that the 
continuum and emission-line light curves follow the same 
underlying variability without an intrinsic delay. We 
calculate the one-sided probability
\begin{equation}
    p_0 = \frac{n_{\rm ext}+1}{N_0+1},
\end{equation}
where $N_0$ is the number of valid simulated delays and 
$n_{\rm ext}$ is the number of simulated delays greater 
than or equal to the measured delay.
Based on these criteria, we assign the measurements to 
four preliminary classification categories. Their robustness 
is further investigated in Sect.~\ref{sec:robustness}.

\paragraph{Lag measured.}
Measurements with $p_{\rm rmax}<0.05$, $p_0<0.05$, and 
at least 90\,\% of the FR/RSS realisations yielding an 
accepted lag.

\paragraph{Tentative.}
Measurements with $0.05 \leq p_{\rm rmax} < 0.20$. 
Although these correlations are less readily distinguished 
from those arising from random-walk realisations, they may 
still reflect genuine emission-line responses and warrant 
further investigation.

\paragraph{Not significant.}
Measurements with $p_{\rm rmax}\geq0.20$.
In these cases, random-walk realisations frequently produce correlations
at least as strong as the observed one, providing insufficient evidence
for a genuine line response.

\paragraph{Correlated, delay not shown.}
Measurements with $p_{\rm rmax}<0.05$ but $p_0\geq0.05$, 
indicating statistically significant correlations without 
a significant detection of a non-zero delay.

\section{Results}\label{sec:results}
\subsection{Emission-line variability and data quality}\label{sec:lc_var_res}

Table~\ref{tab:samp_var} summarises the variability detections 
for the emission-line complexes, with individual measurements 
listed in Table~\ref{tab:var_sample}. Variability is detected 
in 47 out of 78 H$\alpha$ and 34 out of 116 H$\beta$ light 
curves, whereas only three variability detections are obtained 
among the 701 light curves of the remaining complexes.

\begin{figure}
    \centering
    \includegraphics[width=1\linewidth]{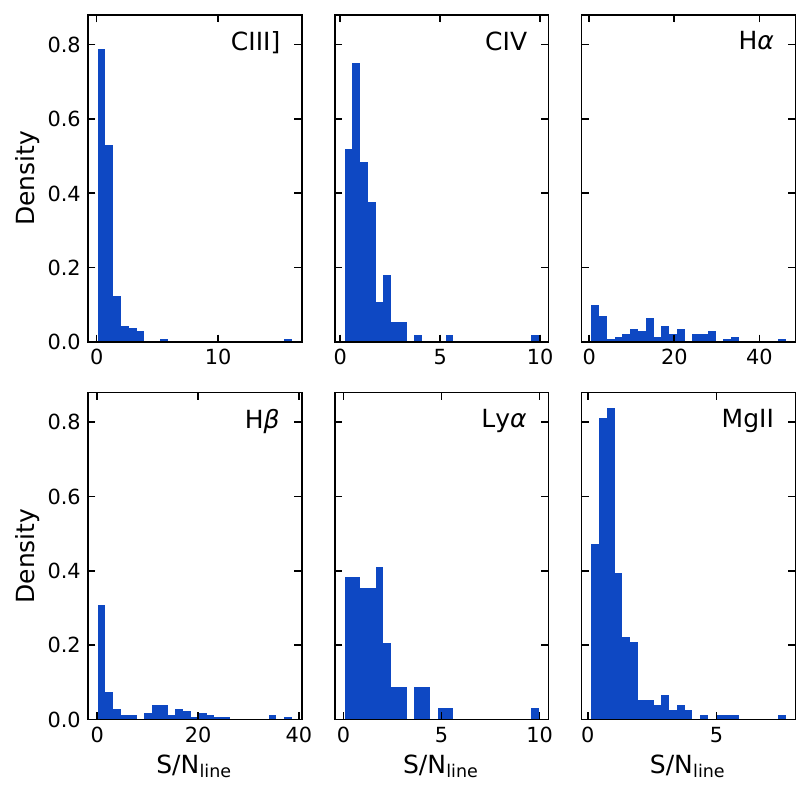}
    \caption{Distributions of the median signal-to-noise ratio 
(S/N$_{\rm line}$) of the extracted light curves for the 
six emission-line complexes.}
    \label{fig:sn_per_line}
\end{figure}

Figure~\ref{fig:sn_per_line} shows the S/N distributions of 
the extracted emission-line light curves. We define 
S/N$_{\rm line}$ as the median inverse uncertainty of the 
fitted relative line amplitude across all visits. A considerable 
fraction of the Balmer-line light curves reaches S/N$>5$, 
while most of the remaining complexes have S/N below 
approximately 2.5-5. This difference is largely associated 
with the brightness distribution of our sample. More than 
90\,\% of the sources in the other emission-line subsamples 
have $G>18.5$\,mag, whereas a considerable fraction of the 
sources with accessible Balmer lines have $G$-band magnitudes 
between 15 and 18.

In addition to the higher S/N, the stronger variability 
of Balmer lines relative to \ion{Mg}{ii} and \ion{C}{iii]} 
\citep{Ulrich1997} favours the recovery of their reverberation 
delays. For fainter sources and weaker emission-line 
complexes, intrinsic variability is more difficult to 
distinguish from measurement noise.

Among the sources with detected line variability, the RM 
compilation of \citet{Seib2026} contains published delays 
for 17 H$\beta$ and three H$\alpha$ sources that are shorter 
than three times their median visit separation. Sparse 
temporal sampling can bias ICCF measurements towards shorter 
delays \citep{Seib2026}. We therefore investigate the 
recoverability of the measured delays using the simulation-based 
consistency framework described in Sect.~\ref{sec:consistency-framework}.

\begin{figure*}
    \centering
    \includegraphics[width=1\linewidth]{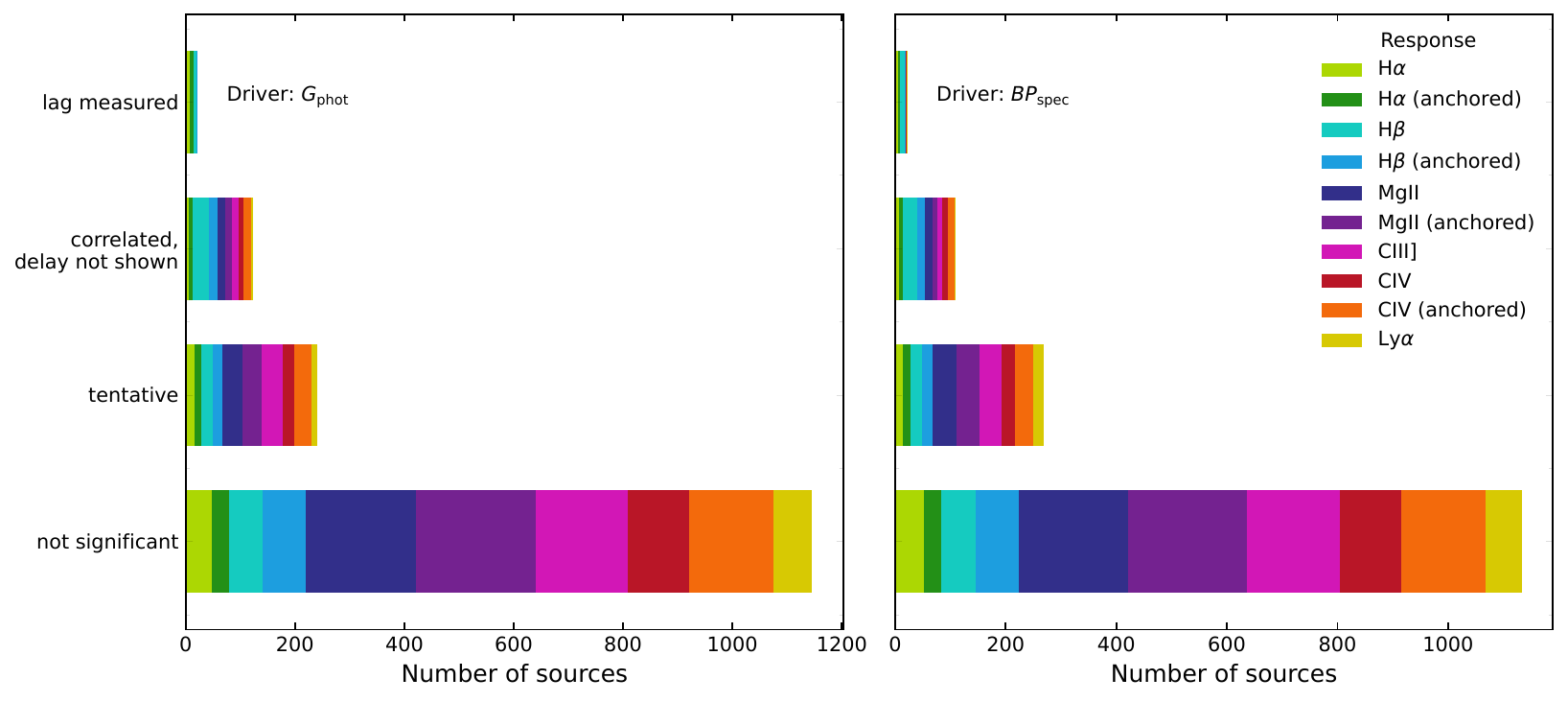}
    \caption{Distribution of lag measurements among the assessment 
categories for each emission-line complex and spectral model. 
Left: $G$-band photometry as the continuum driver. 
Right: Spectroscopically extracted BP continuum as the 
continuum driver.}
    \label{fig:detection_summary}
\end{figure*}

\subsection{Primary lag measurements}\label{sec:lag_detections}\label{sec:redshift_brightness}   

Figure~\ref{fig:detection_summary} summarises the classification 
of the lag measurements for each emission-line complex and 
continuum driver according to the criteria defined in 
Sect.~\ref{sec:validity}. The automated classification provides 
an initial assessment of the measured delays. Additional 
inspection of the light curves, the shape of the ICCF, and 
the influence of individual measurements is required to 
establish their reliability (Sect.~\ref{sec:robustness}).

Following these robustness tests, we identify seven H$\alpha$ 
and four H$\beta$ lag measurements in nine AGN, presented 
in Tables~\ref{tab:lag_measured_halpha} and 
\ref{tab:lag_measured_hbeta}, respectively. For two sources, 
PG 1402+261 and PG 1617+175, we recover delays for both 
Balmer lines, with H$\alpha$ exhibiting longer delays than 
H$\beta$ in both cases. The complete results of the automated 
classification are provided in Table~\ref{tab:lag_sample}.

\begin{table}
    \caption{Observed-frame H$\alpha$ delays in days obtained 
using the adopted and anchored models, with the $G_{\rm phot}$ 
($\tau_G$) and $BP_{\rm spec}$ ($\tau_{BP}$) continuum 
drivers. Superscripts indicate the following.
a) Measurements not considered reliable but reported for 
completeness and consistency with the reliable estimate.
b) Measurements not initially classified as \emph{lag measured} 
but retained following additional robustness tests.
c) Measurements more strongly affected by continuum leakage.}
    \centering
    \begin{tabular}{l l l l l}
    \hline\hline
    & \multicolumn{2}{c}{Adopted} & \multicolumn{2}{c}{Anchored} \\
    \cmidrule(r){2-3}\cmidrule(l){4-5}
    Object & $\tau_G$ & $\tau_{BP}$ & $\tau_G$ & $\tau_{BP}$ \\
    \hline
    PG 1402+261 & $119^{+47}_{-25}$ & $125^{+44}_{-24}$ & - & - \\
    PG 1354+213 & $127^{+56}_{-50}$ & $126^{+123}_{-68}$~\textsuperscript{a} & $126^{+58}_{-42}$~\textsuperscript{a} & $122^{+90}_{-59}$~\textsuperscript{a} \\
    Mrk 1014 & $137^{+50}_{-70}$ & $140^{+45}_{-72}$ & $91^{+55}_{-60}$~\textsuperscript{c} & $101^{+53}_{-65}$~\textsuperscript{c} \\
    PG 1617+175 & $138^{+34}_{-32}$ & $145^{+34}_{-30}$ & - & - \\
    J0101+422 & $177^{+93}_{-82}$ & $183^{+93}_{-80}$~\textsuperscript{b} & - & - \\
    J1203+455& $117^{+74}_{-42}$~\textsuperscript{d} & $122^{+72}_{-42}$ & $113^{+138}_{-42}$& $118^{+131}_{-48}$\\ 
    PG 1626+554 & $116^{+49}_{-45}$~\textsuperscript{b} & $125^{+49}_{-46}$~\textsuperscript{b} & - & - \\
    \hline
    \end{tabular}
    \label{tab:lag_measured_halpha}
\end{table}

\begin{table}
    \caption{Observed-frame H$\beta$ delays in days obtained 
using the adopted and anchored models, with the $G_{\rm phot}$ 
($\tau_G$) and $BP_{\rm spec}$ ($\tau_{BP}$) continuum 
drivers. Superscripts indicate the following.
a) Derived from combining \Gaia observations with
ground-based observations from \citet{Woo2024}}
    \centering
    \begin{tabular}{l l l l l}
    \hline\hline
        & \multicolumn{2}{c}{Adopted} & \multicolumn{2}{c}{Anchored} \\
    \cmidrule(r){2-3}\cmidrule(l){4-5}
    Object & $\tau_G$ & $\tau_{BP}$ & $\tau_G$ & $\tau_{BP}$ \\
    \hline
    PG 1402+261 & $31^{+22}_{-27}$ & $38^{+22}_{-27}$ & - & - \\
    PG 1617+175 & $51^{+33}_{-28}$ & $57^{+42}_{-26}$ & - & - \\
    PG 1612+261 & $30^{+17}_{-20}$ & $37^{+17}_{-17}$ & $-6^{+20}_{-18}$ & $4^{+20}_{-19}$ \\
    PG 1322+659 & - & $48^{+10}_{-10}$~\textsuperscript{a} & - & - \\
    \hline
    \end{tabular}
    \label{tab:lag_measured_hbeta}
\end{table}

\begin{figure}
    \centering
    \includegraphics[width=1\linewidth]{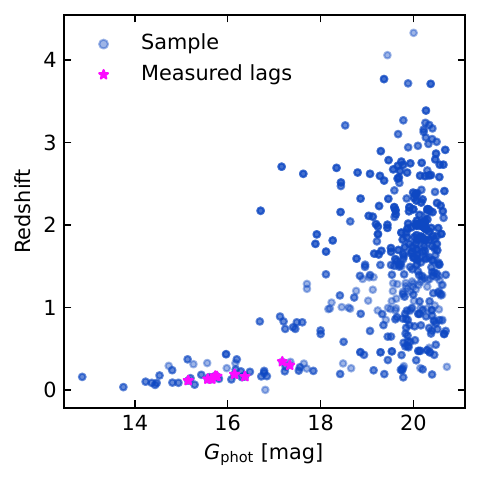}
    \caption{Photometric $G$-band magnitude as a function of redshift for
    the entire sample (blue) and the AGN with reliable emission-line lag
    measurements (magenta)}
    \label{fig:lag_z_vs_g}
\end{figure}

Figure~\ref{fig:lag_z_vs_g} shows the distribution of redshifts 
and $G$-band magnitudes for the entire sample and the AGN 
with reliable lag measurements. All successful measurements 
are obtained for sources with $z<0.4$ and 
$G_{\rm phot}<17.5$\,mag. These values characterise the 
observational regime in which BLR delays are recovered 
for our sample rather than representing strict detection 
limits of Gaia.

\subsection{Robustness and recoverability of the lag measurements}\label{sec:robustness}

Although the automated classification assesses the statistical 
significance of the measured delays, their reliability may 
be affected by the sparse temporal sampling, individual 
outliers, and long-term variability of the light curves. 
We investigate these effects through simulation-based consistency 
tests, the removal of individual outliers, a sliding-window 
analysis of the ICCF, and detrending of the light curves. 
These tests allow us to assess the recoverability of the 
measured delays and their sensitivity to individual measurements 
and different observing intervals.

\subsubsection{Simulation-based consistency framework}\label{sec:consistency-framework}

The recovery of time delays with the ICCF depends on both 
the S/N and the temporal sampling of the light curves 
\citep{Li2019,Seib2026}. To assess the recoverability of 
the measured delays, we generate 1000 DRW realisations 
for each source using the measured lag, rms, conservative $\text{S/N}=15$, and 
temporal sampling of the observed light curves 
\citep{Seib2026}. We compare the resulting distribution 
of ICCF centroids with the measured delay and its 
uncertainties, and determine the fraction of simulations 
yielding a valid centroid.

The simulations indicate no substantial bias in the 
recovered delays for the investigated candidates, except 
for PG 1226+023. Despite a high success fraction 
($\sim95$\,\%), the distribution of recovered centroids 
is considerably broader than the measured uncertainties 
(Fig.~\ref{fig:obs_sim_example}). This suggests that the 
delay is poorly constrained by the available observations, 
possibly owing to the limited number of visits (32).

\subsubsection{Sensitivity to individual outlier measurements}
In sparsely sampled light curves, individual measurements 
can strongly influence the ICCF. We investigate this effect 
by repeating the time-delay analysis after removing individual 
measurements that deviate substantially from the surrounding 
light-curve behaviour.

In J1203+455, the spectroscopic H$\alpha$ light
curve exhibits a pronounced decrease in flux at day 2666, inconsistent 
with the variability observed in neighbouring visits on 
timescales of $\lesssim100$\,d. No corresponding decrease 
is observed in the adopted model. Removing this measurement 
substantially increases the correlation, yielding an ICCF 
consistent with that obtained using the adopted model 
(Fig.~\ref{fig:J1203+455_before_after}).

A similar effect is observed for the H$\beta$ light curve 
of PG 1612+261 (Fig.~\ref{fig:PG_1612+261_Hbeta_before_after}). 
In this case, the outlier coincides with a local minimum 
in the continuum light curve, enhancing the correlation 
at zero delay and potentially biasing the measured lag 
towards shorter values.

However, outlier removal does not necessarily resolve 
ambiguous correlation features. In J1059+665, removing 
two outliers from the anchored light curve slightly 
increases the correlation in the tail of the ICCF, while 
its double-peaked structure remains largely unchanged 
(Fig.~\ref{fig:J1059+665_before_after}). The resulting 
CCCD does not provide a sufficiently well-constrained delay. 
The interpretation of more complex reverberation signatures 
and the potential of Gaia to investigate the underlying 
BLR geometry will be addressed in future work.

These examples illustrate the sensitivity of the ICCF to 
individual measurements. Outlier removal should therefore 
be regarded as a robustness test rather than a general 
procedure for recovering reverberation signals.

\subsubsection{Temporal stability of the cross-correlation function}

The ICCF computed over the full observing period may be 
influenced by correlation features associated with particular 
epochs. To assess their temporal stability, we perform a 
sliding-window analysis using the $BP_{\rm spec}$ continuum 
as the driver, adopting windows of 1000\,d shifted in steps 
of 200\,d.

For PG 1617+175, the ICCF of the H$\alpha$ light curve 
exhibits two prominent features, one at approximately 
200\,d and another near 800\,d 
(Fig.~\ref{fig:PG_1617+175_appendix}). The shorter-delay peak 
remains prominent throughout the individual windows and 
exhibits a more nearly Gaussian shape, with the correlation 
decreasing more rapidly towards longer delays. This contrasts 
with the full-baseline ICCF, which exhibits an extended 
region of high correlation before rising again towards 
the boundary of the lag-search range. The absence of this 
extended feature in the individual windows, together with 
the persistence of the shorter-delay peak, motivates 
restricting the lag-search range to $-300$ to $+400$\,d.

A different behaviour is observed for PG 1626+554, whose 
H$\alpha$ ICCF exhibits two neighbouring peaks 
(Fig.~\ref{fig:PG_1626+554_before_after}). The overall shape 
of the ICCF remains similar across the individual windows, 
although the correlation decreases during later observing 
periods. An additional feature emerges at approximately 
400\,d. The emission-line light curve exhibits increased 
scatter at later epochs that cannot readily be explained 
by the observed continuum variability. Restricting the 
analysis to measurements up to day 3100 yields a smoother 
ICCF with a broad correlation peak.

In PG 1612+261, the ICCF of the H$\alpha$ light curve 
exhibits a peak close to zero delay, followed by an extended 
region of high correlation (Fig.~\ref{fig:PG_1612+261_appendix}). 
The sliding-window analysis suggests that this structure 
is strongly influenced by autocorrelated variability. 
Although the automated pipeline initially identifies a 
significant delay, the additional analysis does not support 
a reliable lag measurement for H$\alpha$.

These examples demonstrate that the sliding-window analysis 
provides an additional diagnostic for distinguishing persistent 
correlation features from those associated with particular 
observing intervals. However, the sensitivity to longer 
delays decreases when shorter observing windows are used.

\begin{figure*}
    \centering
    \includegraphics[width=1\linewidth]{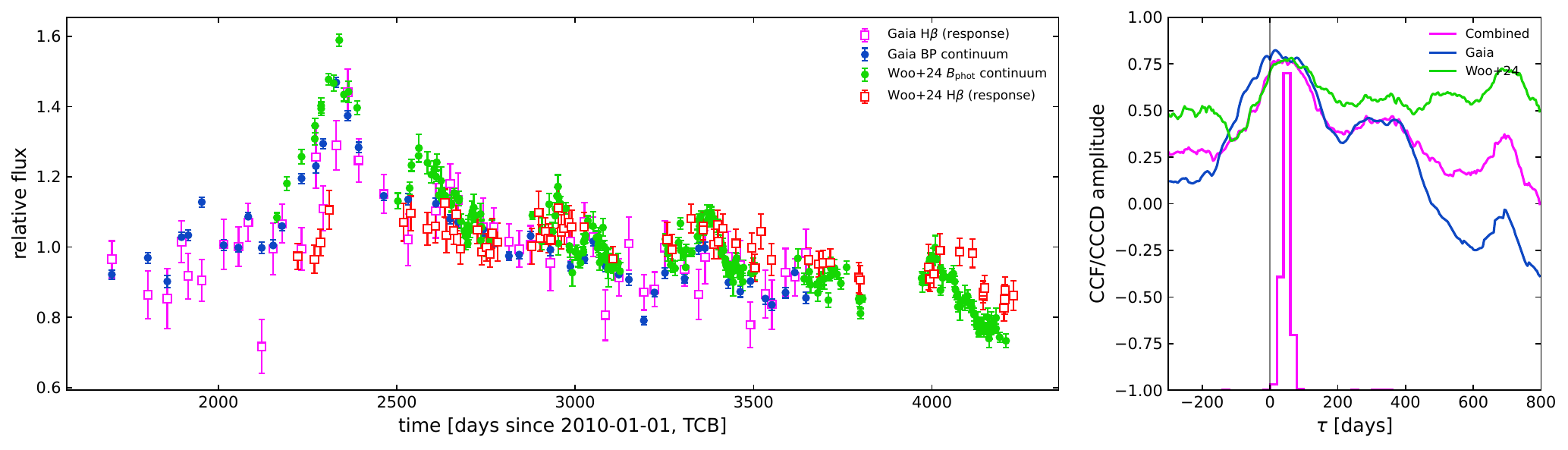}
    \caption{H$\beta$ reverberation mapping of PG 1322+659 
using combined \Gaia and ground-based observations 
from \citet{Woo2024}. Left: The $BP_{\rm spec}$ continuum 
(blue) and H$\beta$ light curve obtained using the adopted 
model (magenta), together with the $B_{\rm phot}$ continuum 
(green) and H$\beta$ light curve (red) from \citet{Woo2024}. 
All light curves are normalised to their respective means. 
Right: ICCFs obtained from the \Gaia observations (blue), 
the ground-based observations using an extended lag-search 
range (green), and the combined light curves (magenta). 
The magenta histogram shows the CCCD obtained from the 
combined observations.}
   \label{fig:woo_gaia_lc}
\end{figure*}

\subsubsection{Limitations on detrending}

We also investigate whether removing long-term trends from 
the light curves improves the recovery of the delays. 
In PG 0052+251, we fit and subtract a linear trend describing 
the long-term decline. However, the ICCF of the detrended 
light curves does not yield a reliable delay 
(Fig.~\ref{fig:PG_0052+251_detrending}).

This result is consistent with the concerns raised by 
\citet{Peterson2004} regarding the reliability of detrending 
sparsely sampled light curves. Since detrending does not 
improve the reliability of the lag measurements for other 
sources either, we do not apply it systematically to 
our sample.

\subsection{Comparison with ground-based RM observations}

The continuum light curve of PG 1322+659 exhibits a 
flare shortly after the beginning of the \Gaia observations. 
This source was also monitored during the H$\beta$ RM 
campaign of \citet{Woo2024}, allowing a direct comparison 
with our measurements. Figure~\ref{fig:woo_gaia_lc} shows 
the light curves from both campaigns, normalised to their 
respective means. The continuum light curves are consistent, 
with minor differences likely arising from the different 
wavelength intervals and temporal sampling of the observations. 
While the H$\beta$ light curve of \citet{Woo2024} covers 
the onset of the flare, its maximum falls within an 
observational gap of approximately 200\,d. The \Gaia 
H$\beta$ light curve covers this maximum, thereby 
complementing the ground-based observations.

We repeat the time-delay analysis by combining the light 
curves from both campaigns. Figure~\ref{fig:woo_gaia_lc} 
compares the ICCF obtained from the combined data with 
those derived from each dataset individually. The \Gaia 
H$\beta$ light curve is likely affected by continuum leakage, 
biasing the measured delay towards zero. The ICCF obtained 
from the ground-based observations exhibits an extended 
correlation tail, while the sliding-window analysis indicates 
that measurements at later epochs contribute less clearly 
defined correlation features. From the combined light 
curves, we obtain a delay of 
$\tau_{\rm cent}=48^{+10}_{-10}$\,d, intermediate between 
the delays obtained from the individual datasets.


\section{Discussion}\label{sec:discussion}

\subsection{Lags on the $R$--$L$ relation}

\begin{figure}
    \centering
    \includegraphics[width=1\linewidth]{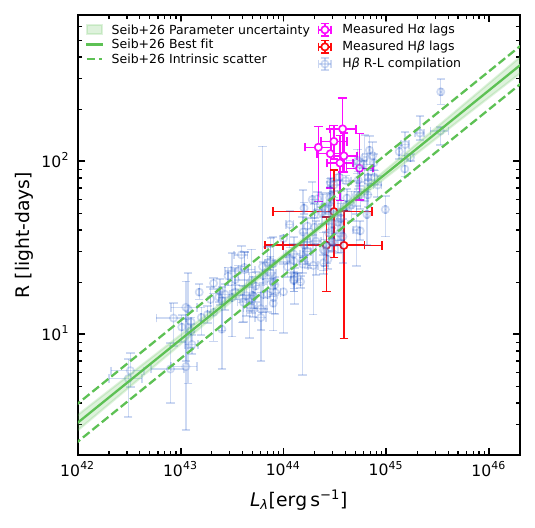}
   \caption{Comparison of the measured BLR sizes with the 
H$\beta$ $R$-$L$ relation of \citet{Seib2026}. Blue circles 
represent AGN from their sample 3, with monochromatic 
rest-frame luminosities at 5100\,\AA. The green solid line, 
shaded area, and dashed lines indicate the best-fitting 
relation, its uncertainties, and intrinsic scatter, 
respectively. Magenta and red symbols represent the 
H$\alpha$ and H$\beta$ measurements from Gaia, respectively, 
with vertical error bars derived from the CCCDs. The 
delays are obtained using the adopted model and the 
$BP_{\rm spec}$ continuum, except for PG 1354+213, for 
which we adopt the $G_{\rm phot}$ continuum. The horizontal 
intervals represent the estimated contributions of the 
AGN continuum to the total $G$-band luminosities, assuming 
continuum fractions between 0.5 and 0.9.}
    \label{fig:rl_comparison}
\end{figure}

Figure~\ref{fig:rl_comparison} compares our rest-frame 
H$\alpha$ and H$\beta$ delays with the H$\beta$ $R$-$L$ 
relation of \citet{Seib2026}. We estimate luminosities 
from the Gaia $G$-band magnitudes using the corresponding 
photometric calibration and luminosity distances. These 
luminosities provide an approximate proxy for the AGN 
continuum luminosity but do not correspond to a fixed 
rest-frame wavelength.

To account approximately for contributions from host-galaxy 
starlight and emission lines, we adopt an AGN continuum 
fraction of $\eta_{\rm{AGN}}=0.5$-$0.9$, yielding 
$L_{\rm{AGN,cont}}=\eta_{\rm{AGN}}L_{G,\rm{total}}$. 
The resulting luminosity intervals represent an assumed 
range of continuum fractions rather than statistical 
measurement uncertainties. Since these luminosities are 
not directly equivalent to the monochromatic continuum 
luminosities at $5100\,\text{\AA}$, the comparison is 
intended to be qualitative.

\subsection{Limitations}

The applicability of Gaia to BLR RM depends on both 
the reliability of the spectral decomposition and the 
observational characteristics of the epoch spectra.

\begin{figure}
    \centering
    \includegraphics[width=1\linewidth]{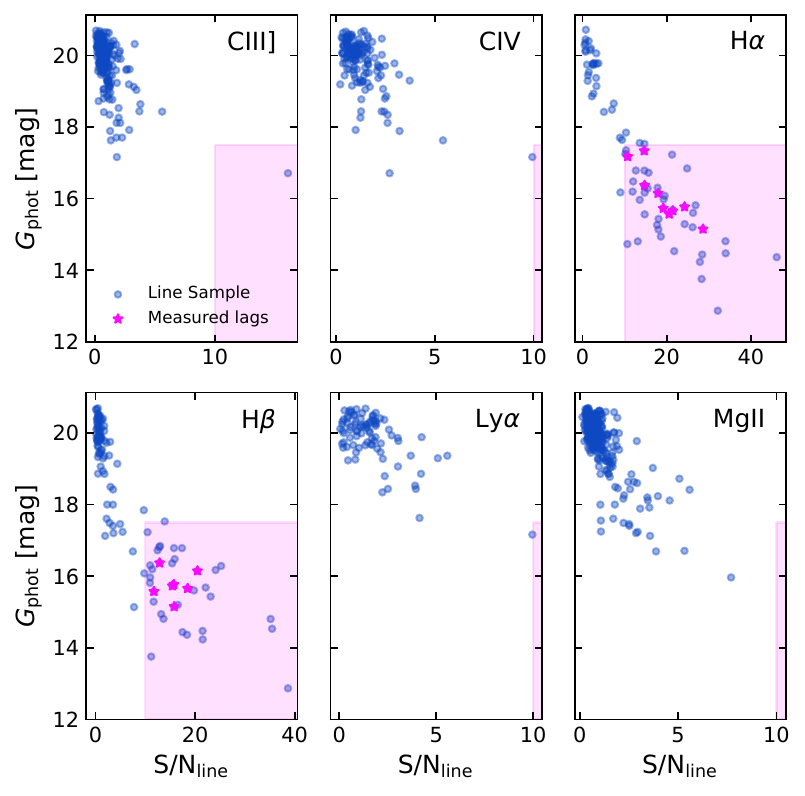}
    \caption{Photometric $G$-band magnitude against the S/N$_{\rm line}$ of the line-complex
    samples (blue) compared to those with confident lag measurements (magenta). The magenta
    shaded area indicates the empirical thresholds for $G$-band magnitude and S/N$_{\rm line}$ for which we recovered line reverberation lags.}
    \label{fig:mag_vs_sn_meas}
\end{figure}

\subsubsection{Limitations in the methodology}

As demonstrated in Sect.~\ref{sec:robustness}, the 
automated classification of marginal or ambiguous lag 
measurements remains challenging and requires individual 
inspection. Additional limitations arise from the 
reconstruction of emission-line light curves using 
partially calibrated epoch spectra. The reconstruction 
of individual spectra in physical units involves an 
ill-conditioned inverse problem \citep{Montegriffo2026}, 
making the forward-modelling approach described in 
Sect.~\ref{sec:lightcurves} particularly suitable for 
observations with limited S/N.

However, this approach introduces a dependence on the 
spectral templates and, in particular, on the definition 
of the underlying continuum (Sect.~\ref{sec:templates}). 
Continuum leakage into the reconstructed emission-line 
light curves introduces an artificial correlation at 
zero delay, potentially biasing the measured lags towards 
shorter values. Conversely, assigning emission-line flux 
to the continuum may reduce the amplitude of the recovered 
line variability. Our leakage analysis 
(Appendix~\ref{app:leakage}) suggests that these systematic 
effects are generally smaller than the statistical 
uncertainties of the reported delays, although residual 
biases cannot be excluded.

Additional difficulties arise near the edges of the BP 
and RP spectral ranges, where artificial ringing and 
rapid changes in the instrumental response can affect 
the determination of the continuum. To minimise these 
effects, we restrict our analysis to wavelengths between 
390\,nm and 1000\,nm. Emission-line complexes near these 
boundaries and within the region of overlap between BP 
and RP require particular caution.

Finally, the limited spectral resolution of Gaia constrains 
our ability to separate individual spectral features. 
The reconstruction of emission-line light curves becomes 
increasingly difficult for lines with low contrast relative 
to the underlying continuum, particularly in the UV, 
where blended emission features further complicate the 
spectral decomposition.

\subsubsection{Observational limitations}

Although we recover eleven BLR delays, the applicability of 
\Gaia to reverberation mapping remains subject to several 
observational constraints. These arise primarily from 
the limited S/N of the epoch spectra, the wavelength 
coverage of the BP and RP photometers, the sparse 
temporal sampling, and the finite observing baseline.

Figure~\ref{fig:mag_vs_sn_meas} shows the $G$-band 
magnitude as a function of S/N$_{\rm line}$ for the six 
emission-line complexes, highlighting the sources with 
reliable lag measurements. Successful lag measurements 
are favoured by S/N$\gtrsim10$ and $G_{\rm phot}<17.5$\,mag,
as indicated by the magenta shaded area. Only a small 
fraction of the sources in the UV subsamples approach 
this regime. The absence of reliable delays for the UV 
emission-line complexes is therefore primarily attributed 
to the difficulty of detecting intrinsic line variability 
above the measurement noise.

Even for sufficiently bright AGN, the wavelength coverage 
of Gaia imposes additional constraints, particularly for 
\ion{C}{iii]}, \ion{C}{iv}, and Ly$\alpha$, which become 
accessible at progressively higher redshifts. The 
combination of cosmological time dilation and the 
luminosity dependence of BLR sizes can result in 
observed-frame delays that constitute a considerable 
fraction of the available observing baseline.

With an observing baseline of $\sim2000$\,d, the recovery 
of observed-frame delays approaching $\sim1000$\,d becomes 
increasingly challenging owing to the reduced temporal 
overlap between the continuum and emission-line light 
curves. At $z=2$, this corresponds to a rest-frame delay 
of approximately 330\,d. According to the \ion{C}{iv} 
$R$-$L$ relation of \citet{Kaspi2021}, an AGN with 
$\lambda L_\lambda(1350\text{\AA})\sim10^{45}\,\rm erg\,s^{-1}$ 
has an expected rest-frame delay of approximately 20\,d, 
corresponding to 60\,d in the observed frame at $z=2$. 
At this redshift, such a luminosity corresponds to an apparent AB magnitude of approximately $m_{\rm AB}\sim22$ at the corresponding observed wavelength, making precise emission-line measurements challenging.

Conversely, an AGN with 
$\lambda L_\lambda(1350\text{\AA})\sim10^{47}\,\rm erg\,s^{-1}$ 
would have an expected observed-frame delay of approximately 
470\,d at the same redshift. Although the higher apparent 
brightness favours more precise spectroscopic measurements, 
the longer delay reduces the temporal overlap available 
for the time-delay analysis. Thus, the combination of 
instrumental sensitivity, temporal sampling, and the 
finite observing baseline constrains the recovery of 
UV emission-line delays 
\citep{Shen2024,Kaspi2021,McDougall2026}.

The observational constraints are less restrictive for 
\ion{Mg}{ii}, which becomes accessible at $z\gtrsim0.4$, 
where shorter observed-frame delays can potentially be 
recovered. Nevertheless, the interpretation of \ion{Mg}{ii} 
reverberation measurements presents additional challenges. 
The distribution of published \ion{Mg}{ii} delays in the 
$R$-$L$ plane exhibits considerable scatter.\footnote{\url{https://github.com/Juri-W-S/pyRMTools/blob/main/results/figures/md_fig/rl_mg2.png}} 
Whether this scatter reflects intrinsic diversity among 
AGN, limitations in the observational data, or the 
presence of emission components that respond weakly to 
continuum variations remains an open question. The presence 
of non-reverberating emission components has previously 
been identified in \ion{C}{iv} \citep{Denney2012}. Thus, 
even when the observational requirements for measuring 
\ion{Mg}{ii} delays are satisfied, their physical 
interpretation may require further investigation.

Overall, the applicability of Gaia to BLR RM depends 
strongly on the emission line under consideration. While 
instrumental sensitivity, wavelength coverage, and temporal 
sampling constrain the recovery of UV emission-line delays, 
\ion{Mg}{ii} offers a more favourable observational window 
at lower redshifts. The Balmer lines remain the most 
favourable candidates in our sample owing to the higher 
apparent brightness of the AGN, the higher S/N of their 
emission-line light curves, and their stronger variability. 
Nevertheless, particularly for H$\beta$, uncertainties 
associated with the spectral decomposition require careful 
assessment of individual lag measurements.

\section{Summary and conclusions}\label{sec:conclusions}

We investigated the feasibility of BLR reverberation mapping 
using \Gaia DR4 epoch spectroscopy for a sample of AGN 
previously targeted by RM campaigns. By extending the 
forward-modelling approach developed for continuum RM 
to the extraction of individual emission-line light curves, 
we demonstrate that BLR reverberation signals can be 
recovered despite the limited spectral resolution and 
sparse temporal sampling of \Gaia. Our main results can 
be summarised as follows.

\begin{enumerate}

    \item   We recover seven H$\alpha$ and four H$\beta$ 
    delays in nine AGN, demonstrating the feasibility 
    of measuring BLR sizes with \Gaia. For two AGN, we 
    recover delays for both Balmer lines, with H$\alpha$ 
    responding on longer timescales than H$\beta$. 
    The Balmer lines are particularly favourable owing 
    to their stronger variability and higher S/N compared 
    to the other emission-line complexes investigated 
    in this work.

    \item   All reliable lag measurements are obtained for 
    AGN at $z<0.4$ and $G_{\rm phot}<17.5$\,mag. Successful 
    measurements are generally associated with emission-line 
    light curves having S/N$\gtrsim10$. These values 
    characterise the observational conditions favourable 
    for lag recovery in our sample rather than representing 
    strict detection limits of \Gaia.

    \item   The reliability of the measured delays depends 
    on both the quality of the spectral decomposition 
    and the temporal sampling of the light curves. 
    Continuum leakage, blended emission features, and 
    instrumental effects can introduce systematic biases, 
    while individual outliers and temporally unstable 
    correlation features may compromise the lag measurements. 
    Additional robustness tests and individual inspection 
    are therefore essential for assessing the reliability 
    of the automated classification.

    \item   No reliable delays are recovered for the 
    investigated UV emission-line complexes, primarily 
    owing to their low S/N and the difficulty of detecting 
    intrinsic line variability. For emission lines accessible 
    at higher redshifts, cosmological time dilation and 
    the luminosity dependence of BLR sizes impose additional 
    constraints on lag recovery within the approximately 
    2000\,d observing baseline of \Gaia.

    \item By combining the \Gaia observations of PG 1322+659 
    with published ground-based RM data, we obtain an 
    H$\beta$ delay of $\tau_{\rm cent}=48^{+10}_{-10}$\,d. 
    This example illustrates how the combination of \Gaia 
    and ground-based observations can improve the temporal 
    coverage of individual variability events.

\end{enumerate}

Our results establish \Gaia epoch spectroscopy as a 
complementary resource for BLR RM studies, with the most 
favourable applications currently being measurements of 
Balmer-line delays in bright, low-redshift AGN. The 
observational constraints identified in this work provide 
a basis for selecting suitable candidates for future 
investigations of BLR sizes across the broader \Gaia AGN 
population. Further improvements in spectral decomposition 
and dedicated modelling of individual sources may extend 
its applicability to weaker emission lines.

\begin{acknowledgements}
FPN gratefully acknowledges the generous and invaluable support of the Klaus Tschira Foundation. FPN acknowledges funding from the European Research Council (ERC) under the European Union's Horizon 2020 research and innovation program (grant agreement No 951549).
This work has made use of data from the European Space Agency (ESA) mission Gaia (https://www.cosmos.esa.int/gaia), processed by the Gaia Data Processing and Analysis Consortium (DPAC, https://www.cosmos.esa.int/web/gaia/dpac/consortium). Funding for the DPAC has been provided by national institutions, in particular the institutions participating in the Gaia Multilateral Agreement.
This research has made use of the SIMBAD database, operated at CDS, Strasbourg, France.
This research has made use of \texttt{Astropy}, a community-developed core Python package for astronomy \citep{astropy}, as well as
\texttt{Matplotlib} \citep{matplotlib}, \texttt{Numpy} \citep{numpy}, \texttt{Pandas} \citep{pandas} and \texttt{Scipy}
\citep{scipy}.
\end{acknowledgements}

\bibliographystyle{aa}
\bibliography{Quasar_Linerm_GAIA4}

\begin{appendix}

\section{Light curve variability results and lag measurements}\label{app:lagtable}\label{app:vartable}

Table~\ref{tab:var_sample} presents the variability statistics 
of the extracted emission-line light curves. The columns 
list the object name, emission-line complex, observing 
baseline $T$ in days, median visit separation 
$\Delta\overline{T}$ in days, fractional variability 
amplitude $F_{\rm var}$ (Eq.~\ref{eq:fvar}), its uncertainty 
$\Delta F_{\rm var}$, variability classification according 
to Sect.~\ref{sec:lc_var}, and median S/N$_{\rm line}$ 
of the extracted light curve.

\begin{table*}
    \centering
    \caption{Excerpt from the variability statistics and 
classification of the extracted emission-line light curves.}
    \label{tab:var_sample}
    \begin{tabular}{l l l l l l l l}
    \hline
        \hline
        Object & Complex & $T$ & $\Delta\overline{T}$ & $F_{\rm var}$ & $\Delta F_{\rm var}$ & variability & S/N$_{\rm line}$ \\
        \hline
        PG 1309+355 & H$\alpha$ & 1964 & 36.1 & 0.047 & 0.013 & line variability detected & 18.1 \\
        PG 1309+355 & H$\beta$ & 1964 & 35.6 & 0.061 & 0.008 & line variability detected & 23.1 \\
        PG 1322+659 & H$\alpha$ & 1946 & 37.2 & 0.112 & 0.008 & strong line variability & 19.2 \\
        PG 1322+659 & H$\beta$ & 1946 & 37.6 & 0.118 & 0.010 &\makecell[l]{line variability detected; published\\
        lag shorter than 3 $\times$ the visit spacing} & 15.4 \\
        PG 1351+640 & H$\alpha$ & 1948 & 35.4 & 0.024 & 0.017 & line variability detected & 18.6 \\
        PG 1351+640 & H$\beta$ & 1948 & 35.4 & 0.020 & 0.028 & line variability not detected & 13.2 \\ 
        PG 1354+213 & H$\alpha$ & 1938 & 36.9 & 0.066 & 0.017 & line variability detected & 14.7 \\ 
        PG 1411+442 & H$\alpha$ & 1959 & 34.6 & 0.070 & 0.005 &
        \makecell[l]{strong line variability; published\\lag shorter than 3 $\times$ the visit spacing} & 34.0 \\
        PG 1411+442 & H$\beta$ & 1959 & 34.2 & - & - & line variability not detected & 13.7 \\
        PG 1426+015 & H$\alpha$ & 1961 & 33.8 & 0.061 & 0.005 &
        \makecell[l]{strong line variability; published\\
        lag shorter than 3 $\times$ the visit spacing} & 46.2 \\
        PG 1426+015 & H$\beta$ & 1961 & 33.8 & 0.067 & 0.012 &
        \makecell[l]{line variability detected; published\\
        lag shorter than 3 $\times$ the visit spacing} & 18.4 \\
        \hline
    \end{tabular}
    \tablefoot{See Appendix~\ref{app:vartable} for a description of all columns.}
\end{table*}

Table~\ref{tab:lag_sample} presents the lag measurements 
and their classifications obtained from the automated 
pipeline. The columns list the object name, continuum 
driver, emission-line complex, peak correlation coefficient 
$r_{\rm max}$, observed-frame delay $\tau_{\rm cent}$ 
derived from the CCCD and its central 68\% uncertainty 
interval, percentage of successful FR/RSS centroid 
calculations, probability $p_{\rm rmax}$ of obtaining 
an equal or higher peak correlation from unrelated DRW 
realisations, probability $p_0$ associated with the 
zero-delay hypothesis, and lag classification according 
to Sect.~\ref{sec:validity}.

\begin{table*}
    \centering
    \caption{Excerpt from the lag measurements and their 
classifications obtained from the automated pipeline, 
prior to the additional robustness tests.}
    \label{tab:lag_sample}
    \begin{tabular}{l l l l l l l l l}
    \hline\hline
        Object & driver & response & $r_{\rm max}$ & $\tau_{\rm cent}$ & FR/RSS\% & $p_{\rm rmax}$\% & $p_0$\% & assessment \\ \hline
        3C 249.1 & $G_{\rm phot}$ & H$\alpha$ & 0.44 & $-20^{+478}_{-78}$ & 97.0 & 45.8 & 90.1 & not significant \\ 
        3C 249.1   & $BP_{\rm spec}$ & H$\alpha$ & 0.47 & $-18^{+508}_{-66}$ & 97.9 & 37.7 & 90.8 & not significant \\ 
        J0101+422   & $G_{\rm phot}$ & H$\alpha$ & 0.80 & $176^{+93}_{-78}$ & 99.7 & 4.6 & 0.3 & lag measured \\
        J0101+422   & $G_{\rm phot}$ & H$\beta$ & 0.96 & $12^{+18}_{-20}$ & 99.5 & 0.0 & 10.9 & correlated, delay not shown \\
        J0101+422   & $BP_{\rm spec}$ & H$\alpha$ & 0.78 & $184^{+94}_{-83}$ & 99.9 & 6.0 & 0.3 & tentative \\
        J0101+422   & $BP_{\rm spec}$ & H$\beta$ & 0.96 & $18^{+20}_{-20}$ & 99.6 & 0.0 & 4.4 & lag measured \\
        J0801+512   & $G_{\rm phot}$ & H$\alpha$\ (anchored) & 0.68 & $-99^{+266}_{-68}$ & 82.0 & 1.8 & 91.7 & correlated, delay not shown \\
        J0801+512   & $G_{\rm phot}$ & \ion{Mg}{ii}\ (anchored) & 0.35 & $590^{+104}_{-348}$ & 56.7 & 74 & - & not significant \\
        J0801+512   & $BP_{\rm spec}$ & H$\alpha$\ (anchored) & 0.71 & $-90^{+269}_{-67}$ & 86.9 & 1.3 & 89.6 & correlated, delay not shown \\
        J0801+512   & $BP_{\rm spec}$ & \ion{Mg}{ii}\ (anchored) & 0.30 & $568^{+116}_{-432}$ & 65.9 & 83.0 & 1.4 & not significant \\ 
        \hline
    \end{tabular}
    \tablefoot{See Appendix~\ref{app:lagtable} for a description of all columns. All
    lags are in observed-frame days.}
\end{table*}

\section{Additional diagnostics of the reverberation mapping analysis}

This appendix presents additional figures supporting the 
reverberation mapping analysis described in 
Sect.~\ref{sec:robustness}. These illustrate the effects 
of temporal sampling, outlier removal, and long-term 
trends on the ICCFs and their corresponding centroid 
distributions.

For selected sources, we present sliding-window analyses 
to investigate whether the measured correlation features 
persist throughout the observing baseline or are dominated 
by particular observing intervals. All sliding-window 
analyses use the $BP_{\rm spec}$ continuum as the driver.

\begin{figure}
    \centering
    \includegraphics[width=1\linewidth]{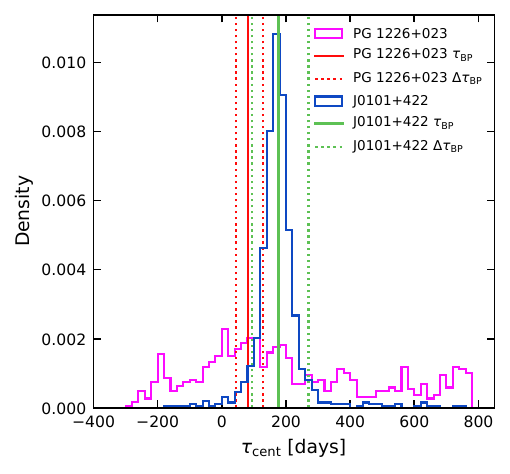}
    \caption{Results of the simulation-based consistency tests 
for J0101+422 (blue) and PG 1226+023 (magenta). The solid 
green and red lines indicate the respective measured delays, 
while the dotted lines indicate their uncertainty intervals. 
Despite high lag-recovery success fractions of 99\,\% and 
95\,\%, respectively, the simulated centroid distributions 
differ considerably in their agreement with the measured 
delays. This illustrates that a high recovery fraction 
alone does not guarantee a reliable lag measurement.}
    \label{fig:obs_sim_example}
\end{figure}

\begin{figure*}
    \centering
    \includegraphics[width=1\linewidth]{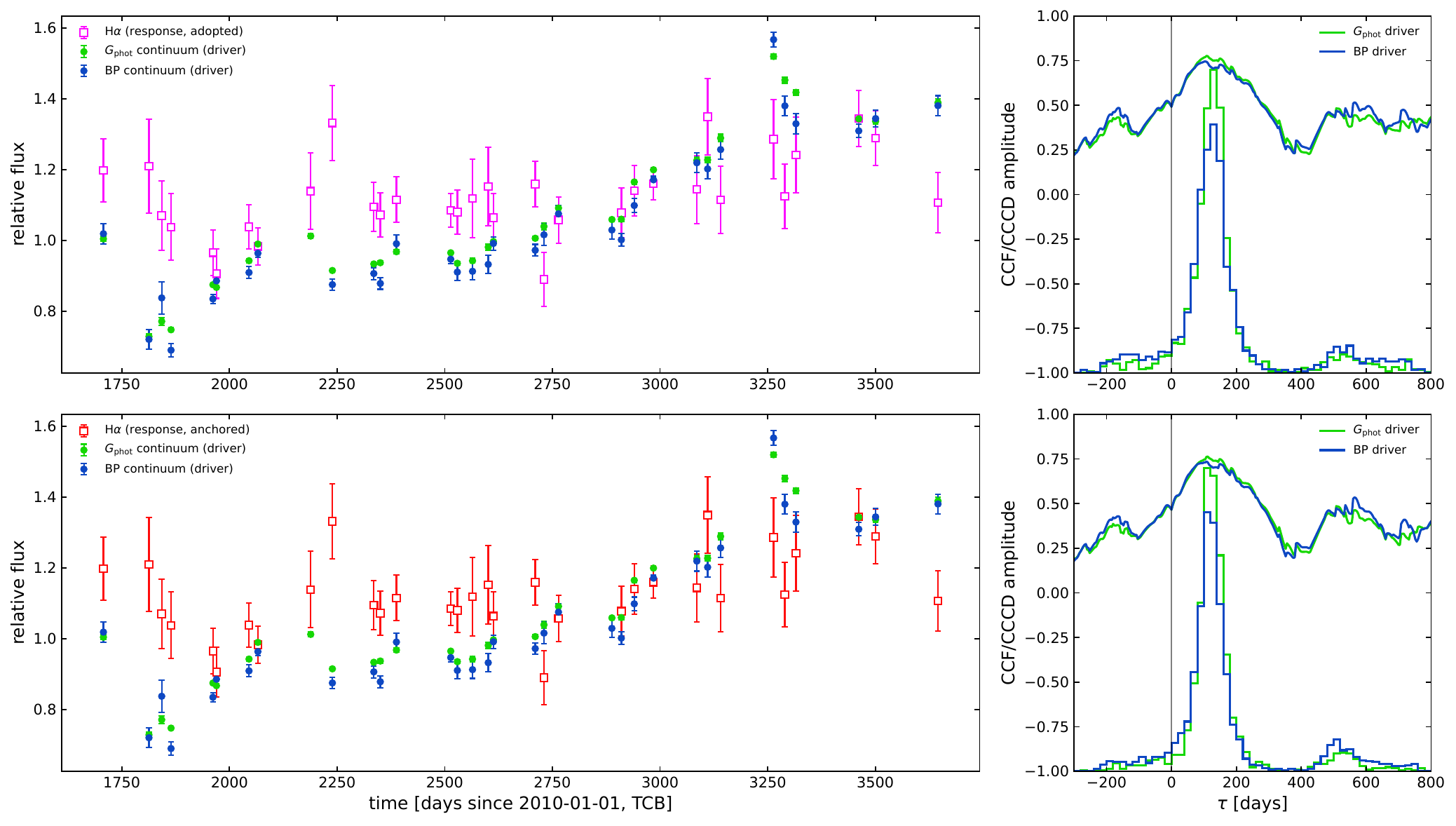}
    \caption{H$\alpha$ reverberation mapping of PG 1354+213. 
Left: $BP_{\rm spec}$ continuum (blue), $G_{\rm phot}$ 
measurements (green), and H$\alpha$ light curves obtained 
using the adopted (upper panel, magenta) and anchored 
(lower panel, red) models. Right: ICCFs and corresponding 
CCCDs obtained using the $BP_{\rm spec}$ (blue) and 
$G_{\rm phot}$ (green) continuum drivers.}
    \label{fig:PG_1354+213_results.pdf}
\end{figure*}

\begin{figure*}
    \centering
    \includegraphics[width=1\linewidth]{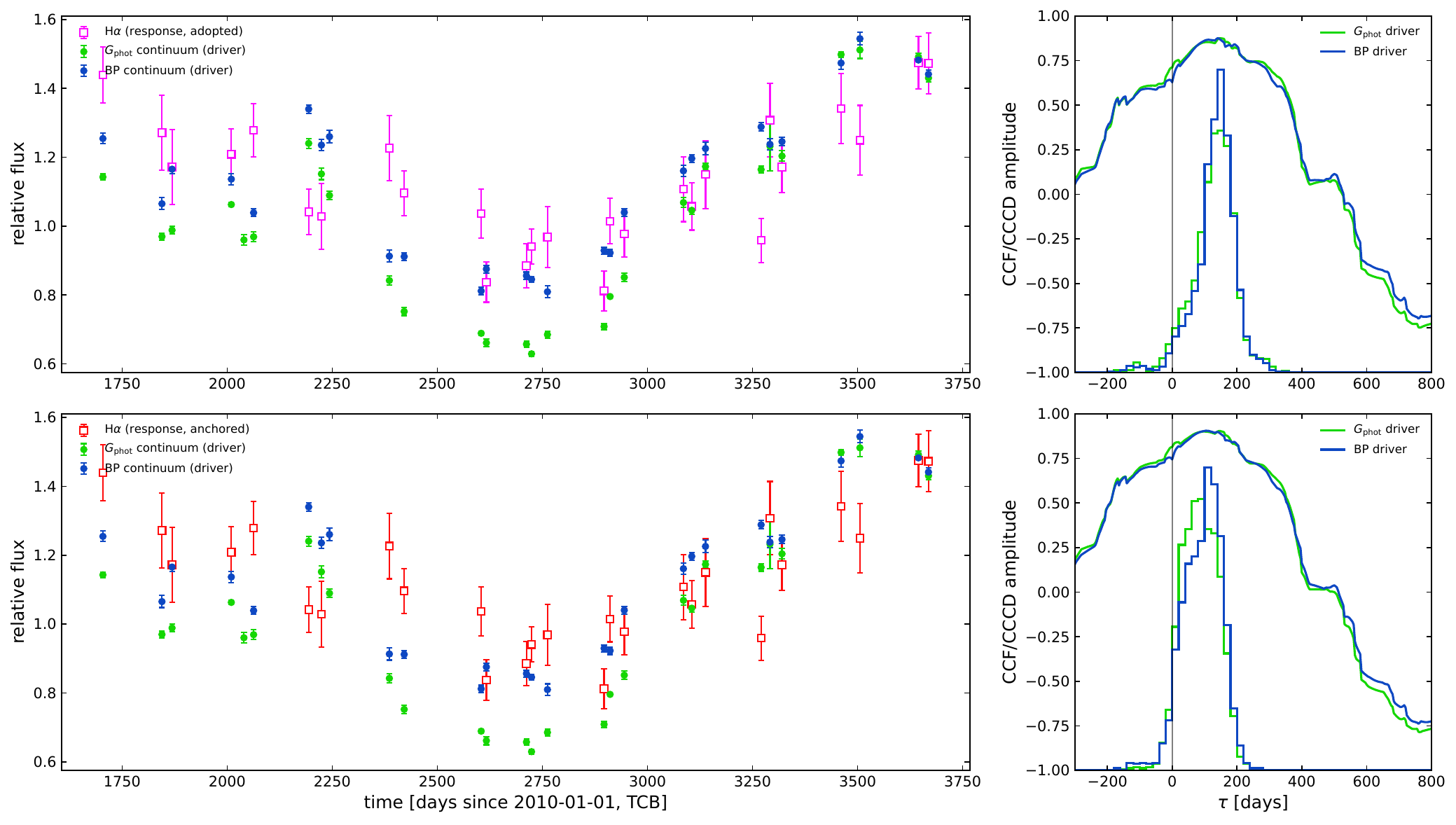}
    \caption{Same as Fig.~\ref{fig:PG_1354+213_results.pdf}, 
but for Mrk 1014.}
    \label{fig:Mrk_1014_results}
\end{figure*}

\begin{figure*}
    \centering
    \includegraphics[width=1\linewidth]{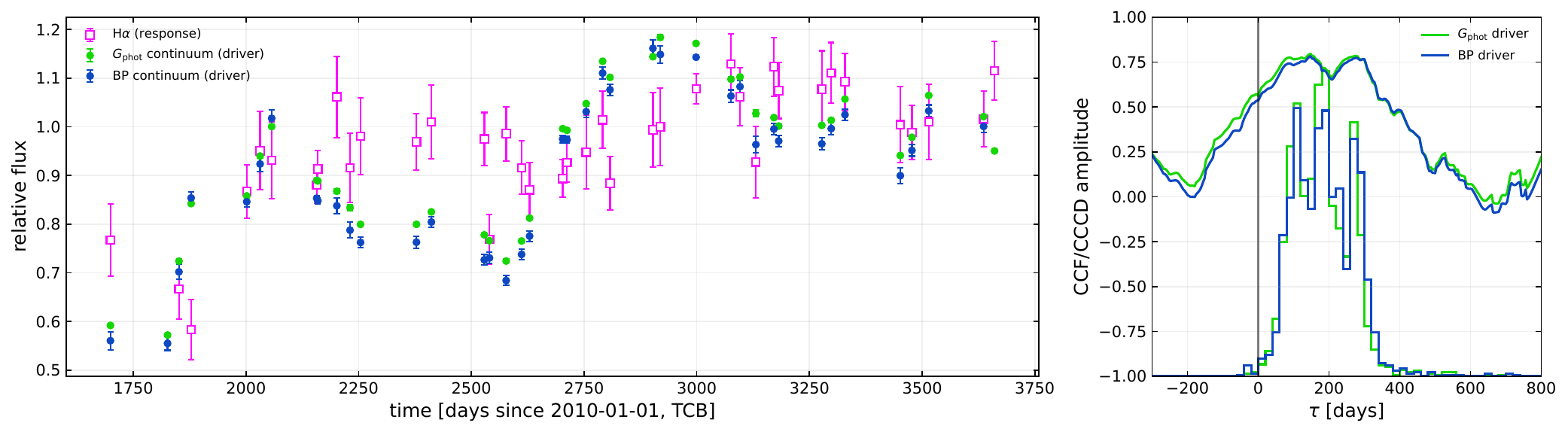}
    \caption{Same as Fig.~\ref{fig:PG_1354+213_results.pdf}, 
but for J0101+422, showing only the results obtained 
with the adopted model.}
    \label{fig:placeholder}
\end{figure*}

\begin{figure*}
    \centering
    \includegraphics[width=1\linewidth]{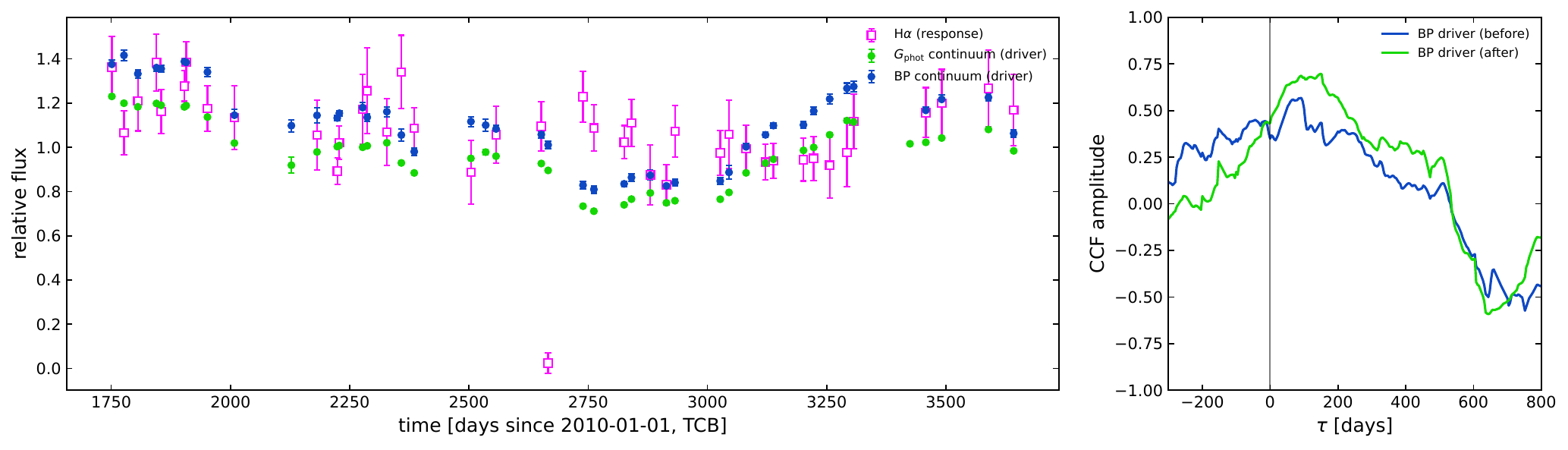}
    \caption{Effect of outlier removal on the H$\alpha$ 
reverberation mapping results for J1203+455. 
Left: $BP_{\rm spec}$ continuum (blue), $G_{\rm phot}$ 
measurements (green), and H$\alpha$ light curve (magenta). 
Right: ICCF before (blue) and after (green) removing 
the outlier at 2666\,d.}
    \label{fig:J1203+455_before_after}
\end{figure*}

\begin{figure*}
    \centering
    \includegraphics[width=1\linewidth]{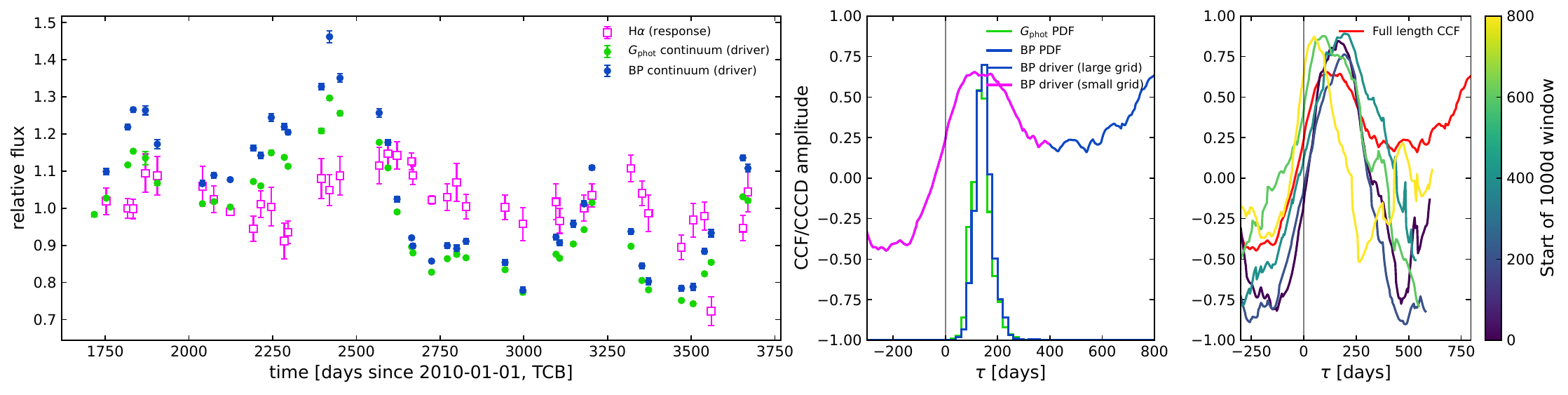}
    \caption{H$\alpha$ reverberation mapping and sliding-window 
analysis of PG 1617+175. Left: $BP_{\rm spec}$ continuum 
(blue), $G_{\rm phot}$ measurements (green), and H$\alpha$ 
light curve obtained using the adopted model (magenta). 
Centre: ICCFs obtained using the $BP_{\rm spec}$ continuum 
over lag ranges of $-300$ to $+800$\,d (blue) and 
$-300$ to $+400$\,d (magenta). The blue and green histograms 
show the CCCDs obtained using the $BP_{\rm spec}$ and 
$G_{\rm phot}$ continuum drivers, respectively, over the 
restricted lag range. Right: ICCFs for successive 1000\,d 
observing windows, colour-coded by their starting times, 
compared with the full-baseline ICCF (red). The shorter-delay 
peak persists across the individual observing windows.}
    \label{fig:PG_1617+175_appendix}
\end{figure*}

\begin{figure*}
    \centering
    \includegraphics[width=1\linewidth]{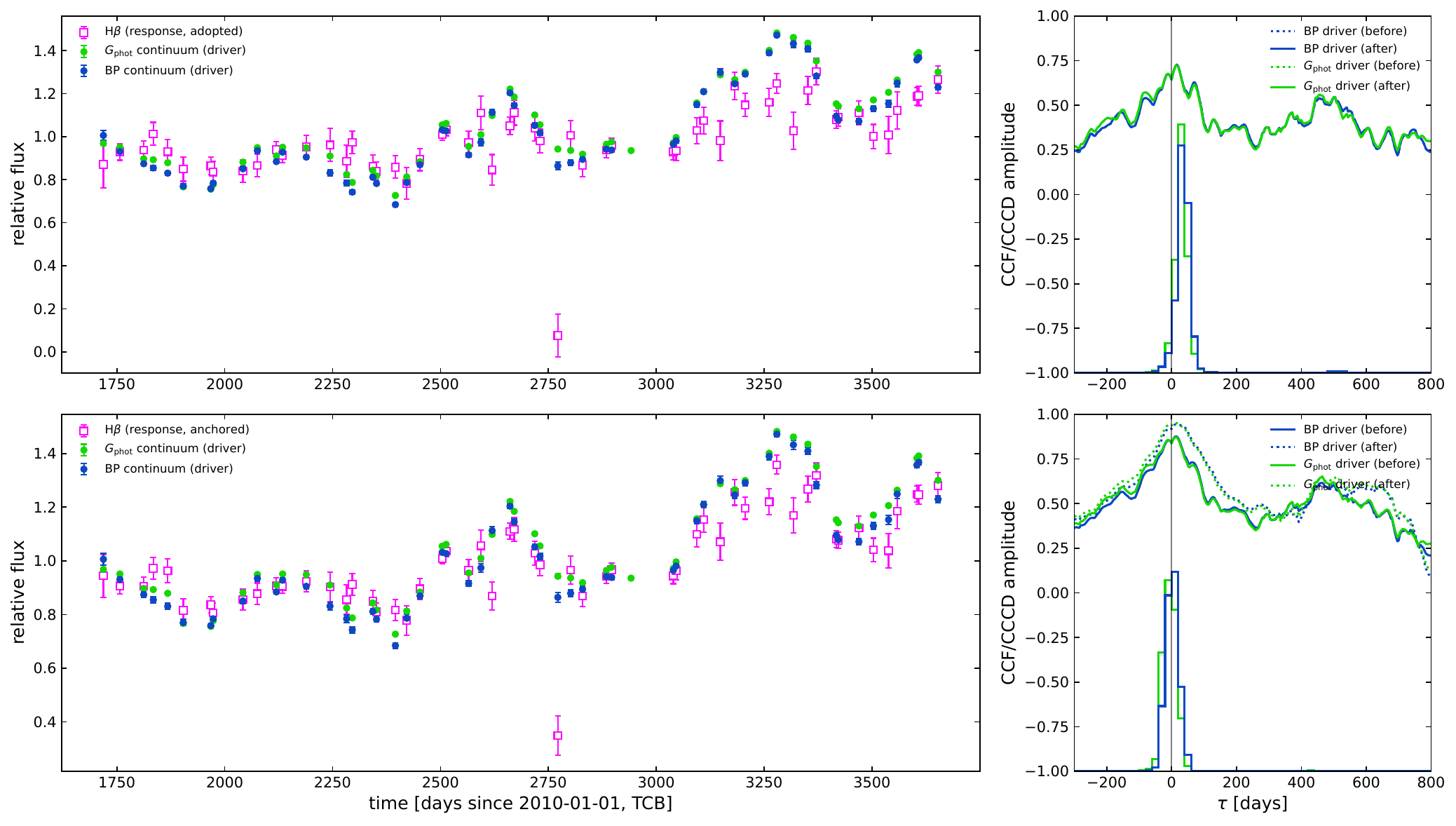}
    \caption{Effect of outlier removal on the H$\beta$ 
reverberation mapping results for PG 1612+261. 
Left: $BP_{\rm spec}$ continuum (blue), $G_{\rm phot}$ 
measurements (green), and H$\beta$ light curves (magenta) 
obtained using the adopted (upper panel) and anchored 
(lower panel) models. Right: ICCFs before (dotted) and 
after (solid) removing the outlier at 2770\,d. Blue and 
green curves correspond to the $BP_{\rm spec}$ and 
$G_{\rm phot}$ continuum drivers, respectively. The 
histograms show the CCCDs obtained after outlier removal.}
    \label{fig:PG_1612+261_Hbeta_before_after}
\end{figure*}

\begin{figure*}
    \centering
    \includegraphics[width=1\linewidth]{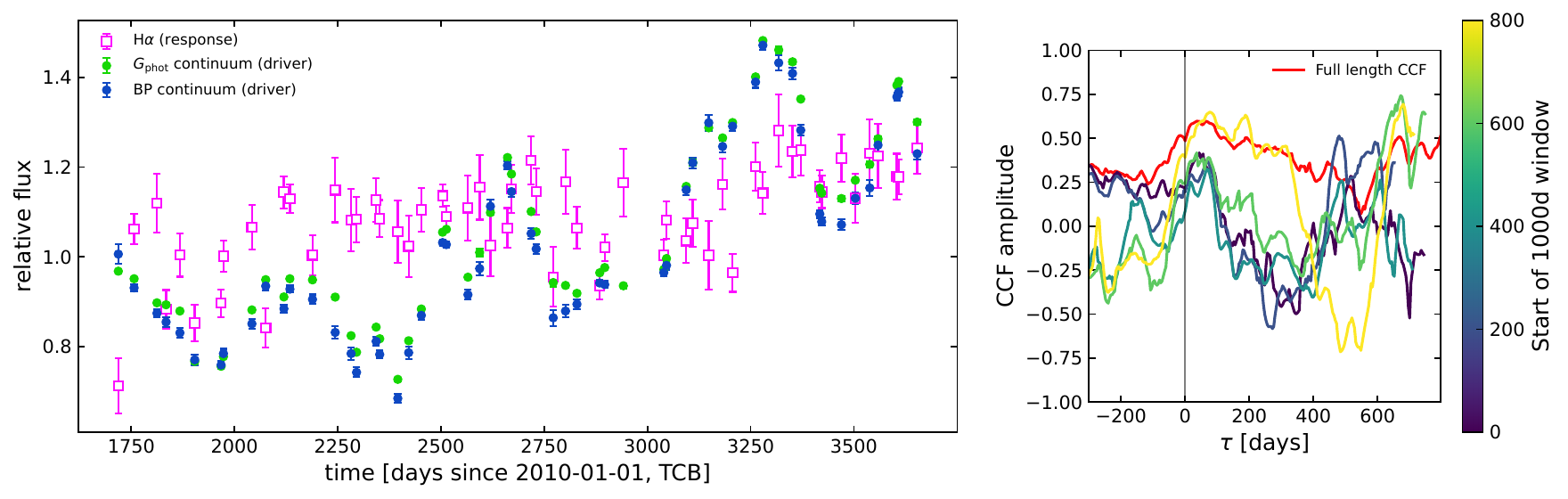}
    \caption{H$\alpha$ reverberation mapping and sliding-window 
analysis of PG 1612+261. Left: $BP_{\rm spec}$ continuum 
(blue), $G_{\rm phot}$ measurements (green), and H$\alpha$ 
light curve obtained using the adopted model (magenta). 
Right: ICCFs for successive 1000\,d observing windows, 
colour-coded by their starting times, compared with the 
full-baseline ICCF (red). The correlation features in the 
individual windows suggest a strong contribution from 
autocorrelated variability, preventing a reliable 
determination of the H$\alpha$ delay.}
    \label{fig:PG_1612+261_appendix}
\end{figure*}

\begin{figure*}
   \centering
    \includegraphics[width=1\linewidth]{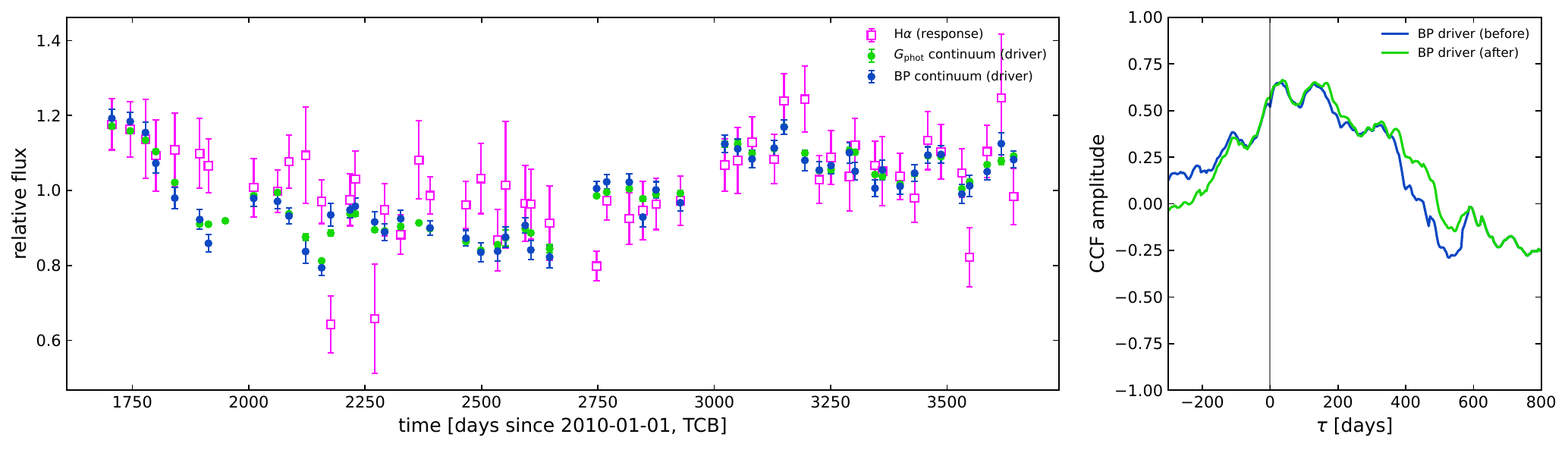}
   \caption{Effect of removing two outliers on the H$\alpha$ 
reverberation mapping results for J1059+665. Left: $BP_{\rm spec}$ continuum (blue), $G_{\rm phot}$ 
measurements (green), and H$\alpha$ light curve (magenta). 
Right: ICCF obtained using the $BP_{\rm spec}$ continuum 
before (blue) and after (green) removing two outliers. 
The double-peaked structure of the ICCF remains largely 
unchanged after outlier removal.}
    \label{fig:J1059+665_before_after}
\end{figure*}

\begin{figure*}
\centering
    \includegraphics[width=1\linewidth]{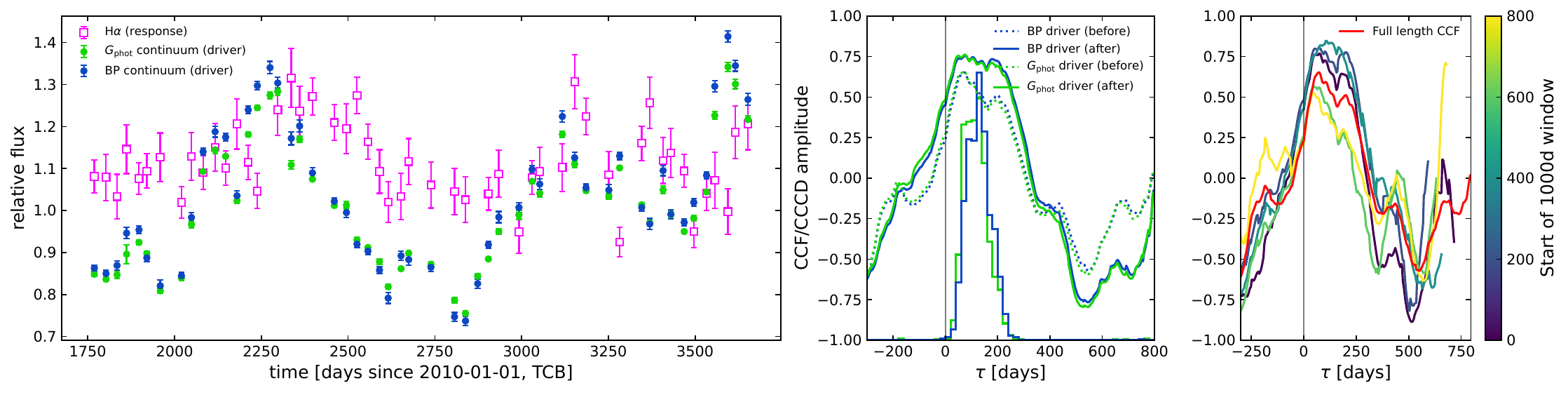}
    \caption{H$\alpha$ reverberation mapping and sliding-window 
analysis of PG 1626+554. Left: $BP_{\rm spec}$ continuum 
(blue), $G_{\rm phot}$ measurements (green), and H$\alpha$ 
light curve obtained using the adopted model (magenta). 
Centre: ICCFs obtained from the full light curves (dotted) 
and the light curves truncated at 3100\,d (solid). Blue 
and green curves correspond to the $BP_{\rm spec}$ and 
$G_{\rm phot}$ continuum drivers, respectively. The 
histograms show the CCCDs obtained from the shorter 
observing baseline. Right: ICCFs for successive 1000\,d 
observing windows, colour-coded by their starting times, 
compared with the full-baseline ICCF (red). The increased 
scatter at later epochs reduces the correlation strength 
without substantially altering the overall ICCF structure.}
    \label{fig:PG_1626+554_before_after}
\end{figure*}

\begin{figure*}
    \centering
   \includegraphics[width=1\linewidth]{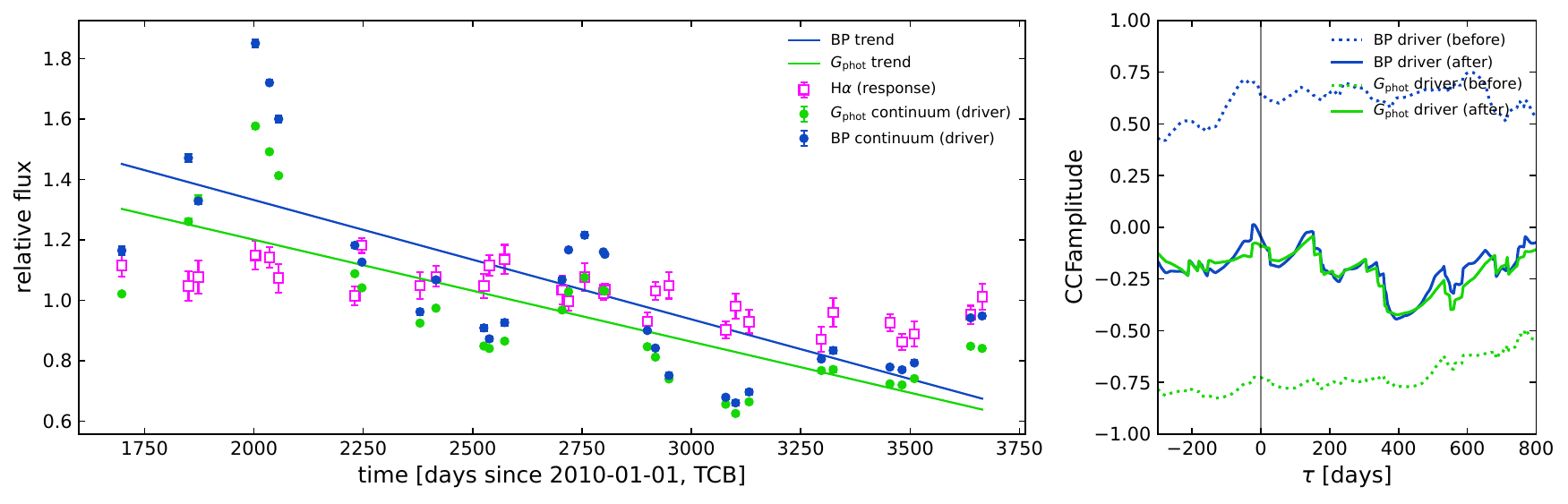}
   \caption{Effect of detrending on the H$\alpha$ reverberation 
mapping results for PG 0052+251. Left: $BP_{\rm spec}$ 
continuum (blue), $G_{\rm phot}$ measurements (green), 
and H$\alpha$ light curve obtained using the adopted 
model (magenta). The solid lines indicate the fitted 
long-term linear trends in the two continuum light curves. 
Right: ICCFs before (dotted) and after (solid) detrending. 
Blue and green curves correspond to the $BP_{\rm spec}$ 
and $G_{\rm phot}$ continuum drivers, respectively. 
Detrending does not yield a reliable H$\alpha$ delay.}
    \label{fig:PG_0052+251_detrending}
\end{figure*}

\section{Continuum leakage}\label{app:leakage}

The emission-line light curves $\ell_{L,j}$ are obtained 
by fitting the emission-line templates $\mathbf{e}_L$ 
simultaneously with the continuum (Eq.~\ref{eq:spec_pred}). 
An imperfect separation of these spectral components may 
result in continuum variations being partially attributed 
to the emission-line light curves, even when the intrinsic 
line flux remains constant. We refer to this effect as \emph{continuum leakage}. 
Similar effects have been discussed in the context of 
photometric RM \citep{Pozo2013}, where continuum 
contributions to the emission-line light curves can 
enhance the correlation at zero delay and bias the 
measured lags towards shorter values.
It is particularly relevant for weak emission lines and 
complexes for which the underlying continuum is poorly 
constrained, such as H$\beta$ near the red edge of the BP 
spectral range.

\subsection{Leakage test}

To quantify continuum leakage, we construct synthetic 
source spectra independently of the emission-line templates 
used in the fitting procedure. These spectra are propagated 
through the instrumental response matrices 
$\mathbf{A}_j\mathbf{D}_j$ of the individual transits.

\paragraph{Reference spectrum.}
We estimate the featureless continuum of each source from 
the ratio of its DR4 mean spectrum to that of a non-variable 
F/G-type control star in the same instrumental system. 
This reduces the influence of rapid variations in the 
instrumental response near the spectral boundaries. 
An asymmetric least-squares baseline is fitted to this 
ratio and subsequently multiplied by the stellar spectrum. 
We consider two baselines sensitive to spectral structures 
down to scales of 15 and 30 samples. The emission-line 
complex is defined as the excess above this continuum 
within its corresponding window, while the remaining 
spectral excess includes Fe\,II emission and other 
emission-line complexes. The two baselines allow us to 
assess the sensitivity of the leakage test to the 
assumed reference spectrum.

\paragraph{Noiseless test and leakage coefficient.}
We keep the emission-line fluxes constant and vary the 
featureless continuum by fractions of $\pm0.15$ and 
$\pm0.30$. The resulting synthetic spectra are propagated 
through the instrumental response of each usable transit 
and fitted using the same procedure as for the observed 
spectra. The leakage coefficient $\kappa_L$ is defined 
as the slope of the recovered fractional variations in 
the emission-line amplitude with respect to those in 
the continuum amplitude,

\begin{equation}
  \kappa_L=\frac{\mathrm{d}\,\ell_L}{\mathrm{d}\,g}\Bigg|_{\text{constant line}} .
\end{equation}
Positive and negative values of $\kappa_L$ indicate 
correlated and anticorrelated responses of the recovered 
emission-line amplitude to continuum variations, 
respectively. Multiplying $|\kappa_L|$ by the observed 
intrinsic continuum variability $\sigma_C$ provides 
an estimate of the apparent variability that would be 
measured for a constant emission line. We compare this 
quantity with the observed intrinsic variability 
$\sigma_L$ of the emission-line light curve through
\begin{equation}\label{eq:leakratio}
  R_L=\frac{|\kappa_L|\,\sigma_C}{\sigma_L}.
\end{equation}
Here, $\sigma_C$ and $\sigma_L$ are the excess rms 
variability amplitudes of the continuum and emission-line 
light curves, respectively.

\subsection{Criterion for accepting a lag}\label{app:leakcrit}
We consider emission-line delays with $R_L<0.25$ to be 
relatively insensitive to continuum leakage for the 
adopted spectral model. This empirical threshold does 
not represent a strict upper limit on the systematic 
bias of the measured delay. Its motivation is based 
on the following considerations.

\emph{(i) Expected bias in the measured delay.}
Consider an extracted emission-line light curve consisting 
of a genuine reverberation response with delay $\tau$ 
and rms amplitude $s_{\rm r}$, together with a positively 
correlated continuum contribution without intrinsic delay 
and with rms amplitude $s_{\rm l}=|\kappa_L|\,\sigma_C$. 
Assuming that the reverberation response is a delayed 
and scaled version of the continuum variability, the 
cross-correlation function can be approximated by the 
sum of two shifted autocorrelation functions. The centroid 
over the full correlation function can then be expressed 
approximately as an amplitude-weighted mean of the 
delays $0$ and $\tau$,
\begin{equation}
  \tau_{\rm obs}\simeq\tau\,\frac{s_{\rm r}}{s_{\rm r}+s_{\rm l}}=\tau\,(1-R_L),\qquad R_L\simeq\frac{s_{\rm l}}{s_{\rm r}+s_{\rm l}},
\end{equation}
where the second approximation assumes that the two 
components are strongly correlated, such that 
$\sigma_L\simeq s_{\rm r}+s_{\rm l}$. If the components 
are uncorrelated, their variances add in quadrature, 
and the leaked component accounts for a fraction 
$R_L^2$ of the total variance (approximately 6\,\% 
for $R_L=0.25$). These considerations provide an 
approximate estimate of the potential influence of 
continuum leakage on the measured delay. However, the 
actual bias also depends on the shape of the ICCF 
and the interval used to calculate its centroid.

\emph{(ii) Comparison with the statistical uncertainties.}
A systematic bias of approximately 25\,\% is comparable 
to or smaller than the typical statistical uncertainties 
of our emission-line delay measurements. The threshold 
$R_L<0.25$ is therefore intended to identify measurements 
for which continuum leakage is unlikely to dominate 
the uncertainty in the recovered delay.

\emph{(iii) Empirical verification.}
For three benchmark quasars, the adopted model yields 
$R_L\approx0.3$-$0.6$ for PG\,0052+251 and 
PG\,0804+761, and $R_L\approx1$ for 3C\,273. 
In injection-recovery simulations using the published 
delays of these sources, the recovered delays are up 
to $35$-$65\,\%$ shorter for the first two sources 
and $85$-$99\,\%$ shorter for 3C\,273. The fractional 
bias is therefore of the order of $R_L$, although 
no systematic shortening is found for the 15-sample 
baseline of PG\,0804+761. The adopted threshold of 
$R_L<0.25$ lies below the values for which we find 
systematic biases exceeding the statistical uncertainties 
in these simulations.

\subsection{Limitations}
The leakage ratio $R_L$ depends on the assumed reference 
spectrum. The two continuum baselines may yield different 
values of $|\kappa_L|$ and, for some emission-line complexes, 
even different signs of $\kappa_L$. Furthermore, the 
approximation presented in Appendix~\ref{app:leakcrit} 
assumes a linear combination of components with identical 
variability patterns and does not explicitly account for 
the temporal sampling of the light curves.

Negative values of $\kappa_L$ may suppress the correlation 
at zero delay and bias the measured lag towards longer 
values. We consider both positive and negative contributions 
through $|\kappa_L|$ in Eq.~\ref{eq:leakratio}. The leakage 
test does not account for contamination of the continuum 
driver by emission-line contributions or for apparent 
variability associated with host-galaxy emission.

A measurement with $R_L\geq0.25$ is not necessarily 
unreliable, but requires additional caution in its 
interpretation. In particular, for $\kappa_L>0$, the 
measured delay may underestimate the intrinsic 
reverberation delay.
\end{appendix}

\end{document}